\documentclass[twocolumn,aps,prl,floatfix,superscriptaddress,nofootinbib]{revtex4-2}
\usepackage{graphicx}
\usepackage{amssymb}
\usepackage{amsmath}
\usepackage[dvipsnames]{xcolor}
\usepackage{colortbl}
\definecolor{newgauge}{HTML}{F3FFF2}
\usepackage{bm}
\usepackage{mathrsfs}
\usepackage[english]{babel}
\usepackage{natbib}
\makeatletter
\newcounter{algorithm}
\renewcommand\thealgorithm{\arabic{algorithm}}
\def\fps@algorithm{tbp}
\def\ftype@algorithm{8}
\def\ext@algorithm{loa}
\def\fnum@algorithm{Algorithm~\thealgorithm}
\newenvironment{algorithm}{\@float{algorithm}}{\end@float}
\makeatother
\usepackage[colorlinks]{hyperref}
\definecolor{LinkColor}{rgb}{0.75, 0, 0}%
\definecolor{CiteColor}{rgb}{0.75, 0, 0}
\definecolor{UrlColor}{rgb}{0.75, 0, 0}%
\hypersetup{linkcolor=LinkColor}
\hypersetup{citecolor=CiteColor}
\hypersetup{urlcolor=UrlColor}
\begin{document}

\newenvironment{aside}
    {\begin{addmargin}[1em]{2em}%
\begin{center} \noindent\rule{0.65\paperwidth}{0.4pt} \end{center}
    }
    {
    \begin{center} \noindent\rule{0.65\paperwidth}{0.4pt} \end{center}
\end{addmargin}
    }

\newcommand\xquote[1]{``#1"}
\newcommand\psinr[2]{$\psi_{{#1}{#2}}^{NR}$}
\newcommand\red[1]{{\color[rgb]{0.75,0.0,0.0} #1}}
\newcommand\redoff[1]{#1}
\newcommand\greenoff[1]{#1}
\newcommand\bred[1]{{\color[rgb]{0.75,0.0,0.0} \textbf{#1}}}
\newcommand\green[1]{{\color[rgb]{0.0,0.60,0.08} #1}}
\newcommand\blue[1]{{\color[rgb]{0,0.20,0.65} #1}}
\newcommand\cyan[1]{{\color[HTML]{00c3ff} #1}}
\newcommand\bluey[1]{{\color[rgb]{0.11,0.20,0.4} #1}}
\newcommand\gray[1]{{\color[rgb]{0.7,0.70,0.7} #1}}
\newcommand\grey[1]{{\color[rgb]{0.7,0.70,0.7} #1}}
\newcommand\white[1]{{\color[rgb]{1,1,1} #1}}
\newcommand\darkgray[1]{{\color[rgb]{0.3,0.30,0.3} #1}}
\newcommand\orange[1]{{\color[rgb]{.86,0.24,0.08} #1}}
\newcommand\purple[1]{{\color[rgb]{0.45,0.10,0.45} #1}}
\newcommand\note[1]{\colorbox[rgb]{0.85,0.94,1}{\textcolor{black}{\textsc{\textsf{#1}}}}}

\newcommand*{\figfactor}{0.495}
\newcommand{\nn}{\nonumber}
\newcommand{\spin}{\mathfrak{s}}
\def\m#1{{\hat{#1}}} %
\def\ma#1{{\hat{#1}_{\bm{a}}}} %
\newcommand{\var}[1]{\mathcal{{#1}}}
\newcommand{\mlam}{{\bm{\lambda}}}
\newcommand{\lam}{{\lambda}}
\newcommand{\mLam}{{\bm{\Lambda}}}
\newcommand{\bigo}[1]{{\cal O}({#1})}
\newcommand{\braket}[2]{ {\langle {#1} \, | \, {#2} \rangle} }
\newcommand{\bra}[1]{ \langle {#1} |  }
\newcommand{\ket}[1]{ | {#1} \rangle }
\newcommand{\ketbra}[2]{ \ket{#1}\bra{#2} }
\newcommand{\tx}[1]{\text{#1}}
\def\T{\dagger}

\definecolor{lightblue}{rgb}{.82,.88,0.95}
\definecolor{lightred}{rgb}{0.95,.86,0.86}
\definecolor{yellow}{rgb}{0.95,0.95,0.86}
\definecolor{green}{rgb}{.90,1,0.95}
\definecolor{lightpurple}{rgb}{.95,0.85,0.95}

\def\prd{Phys.Rev.D}
\def\gt{Georgia Tech}
\def\tk{{Teukolsky}}
\def\mpl{multipole}
\def\ee{Einstein's equations}
\def\toolkit#1{NRDA--Toolkit{#1}}
\def\wf#1{waveform#1}
\def\gr#1{General Relativity#1
  (GR#1)\gdef\gr{GR}}
\def\gwa#1{Gravitational Wave Astrophysics#1}
\def\gwf#1{gravitational waveform#1}
\def\gwa#1{\gw{} astronomy#1}
\def\grad#1{gravitational radiation#1}
\def\nht#1{No-Hair Theorem#1}
\def\BL{Boyer-Lindquist}
\def\Pfr{Parameterized field regularization}
\def\EM{End Matter (EM)\gdef\EM{EM}}
\def\pfr#1{\textit{parameterized field regularization}#1
  (PFR#1)\gdef\pfr{PFR}}

\def\prt#1{Part~(\ref{#1})}
\def\Apx#1{Appendix~(\ref{#1})}
\def\apx#1{Appx.~(\ref{#1})}
\def\capx#1{Appx.~\ref{#1}}
\def\ch#1{Chapter~(\ref{#1})}
\def\cch#1{Chapter~\ref{#1}}
\newcommand{\chs}[2]{Chapters~(\ref{#1}-\ref{#2})}
\newcommand{\cchs}[2]{Chapters~\ref{#1}-\ref{#2}}
\def\Sec#1{Section~\ref{#1}}
\def\sec#1{Sec.~\ref{#1}}
\def\csec#1{Sec.~\ref{#1}}
\newcommand{\csecs}[2]{Secs.~\ref{#1}-\ref{#2}}
\def\tk#1{Teukolsky#1}
\newcommand{\secs}[2]{Secs.~\ref{#1}-\ref{#2}}
\newcommand{\secsa}[2]{Sec.~\ref{#1} and Sec.~\ref{#2}}
\def\Tbl#1{Table~(\ref{#1})}
\def\tbl#1{Table~(\ref{#1})}
\def\ctbl#1{Table~\ref{#1}}
\def\Fig#1{Figure~\ref{#1}}
\def\fig#1{Fig.~\ref{#1}}
\def\cfig#1{Fig.~\ref{#1}}
\newcommand{\figs}[2]{Figures~(\ref{#1}-\ref{#2})}
\newcommand{\Figs}[2]{Figures~(\ref{#1}-\ref{#2})}
\newcommand{\Figsa}[2]{Figures~(\ref{#1}) and (\ref{#2})}
\def\Eqn#1{Equation~(\ref{#1})}
\def\eqn#1{Eq.~(\ref{#1})}
\def\thm#1{Theorem~(\ref{#1})}
\def\cthm#1{Theorem~\ref{#1}}
\def\Thm#1{Theorem~(\ref{#1})}
\def\defn#1{Def.~(\ref{#1})}
\def\cdefn#1{Def.~\ref{#1}}
\def\Defn#1{Definition~(\ref{#1})}
\def\ceqn#1{Eq.~\ref{#1}}
\newcommand{\Eqns}[2]{Equations~(\ref{#1}-\ref{#2})}
\newcommand{\Eqnsa}[2]{Equations~(\ref{#1}) and (\ref{#2})}
\newcommand{\eqns}[2]{Eqs.~(\ref{#1}-\ref{#2})}
\newcommand{\eqnsa}[2]{Eqs.~(\ref{#1}) and (\ref{#2})}
\newcommand{\ceqns}[2]{Eqs.~\ref{#1}-\ref{#2}}
\newcommand{\ceqnsa}[2]{Eqs.~\ref{#1} and \ref{#2}}

\def\tridiag#1{tridiagonal#1}
\def\ply#1{{polynomial#1}}
\def\plys{{polynomials}}
\def\orthog{orthogonality}
\def\da#1{data analysis#1}
\def\sw{spin weighted}
\def\swsh{spin weighted spherical harmonic}
\def\lal#1{LIGO Analysis Library#1
  (LAL#1)\gdef\lal{LAL}}
\def\nrda#1{\nr{} Data Analysis#1
  (NRDA#1)\gdef\nrda{NRDA}}
\def\tt#1{\textit{transverse--traceless}#1
  (TT#1)\gdef\tt{TT}}
\def\et#1{Einstein Telescope#1
  (ET#1)\gdef\et{ET}}
\def\ce#1{Cosmic Explorer#1
  (CE#1)\gdef\ce{CE}}
\def\ego#1{European Gravitational Observatory#1
  (EGO#1)\gdef\ego{EGO}}
\def\lisa#1{Laser Interferometer Space Antenna#1
  (LISA#1)\gdef\lisa{LISA}}
\def\ligo#1{Laser Interferometer Gravitational Wave Observatory#1
  (LIGO#1)\gdef\ligo{LIGO}}
\def\igwn#1{International Gravitational Wave Network#1
  (IGWN)\gdef\igwn{IGWN}}
\def\lvk#1{LIGO-Virgo-Kagra collaboration#1
  (LVK)\gdef\lvk{LVK}}
\def\lv#1{#1
(LIGO-Virgo#1)\gdef\lv{LV}}
\def\virgo#1{Virgo#1}
\def\aligo#1{Advanced LIGO#1
  (Adv. LIGO#1)\gdef\aligo{Adv. LIGO}}
\def\snr#1{signal to noise ratio#1
  (SNR#1)\gdef\snr{SNR}}
\def\psd#1{power spectral density#1
  (PSD#1)\gdef\psd{PSD}}
\def\rom#1{reduced order model#1
  (ROM#1)\gdef\rom{ROM}}
\def\gatech#1{Georgia Institute of Technology#1
  (GaTech#1)\gdef\gatech{GaTech}}
\def\ffi#1{Fixed-Frequency Integration#1
  (FFI#1)\gdef\ffi{FFI}}
\def\sxs#1{Simulating Extreme Spacetimes#1
  (SXS#1)\gdef\sxs{SXS}}
\def\bam#1{Bifunctional Adaptive Mesh#1
  (BAM#1)\gdef\bam{BAM}}
\def\adm#1{Arnowitt-Deser-Misner
	(ADM#1)\gdef\adm{ADM}}
\def\frmse#1{Fractional Root-Mean Square Error
	(FRMSE)\gdef\frmse{FRMSE}}

\def\bh#1{black hole#1
 (BH#1)\gdef\bh{BH}}
\def\bbh#1{binary black hole#1
 (BBH#1)\gdef\bbh{BBH}}
\def\bhb#1{\bh{} binary#1}

\def\qnm#1{Quasi-Normal Mode#1
(QNM#1)\gdef\qnm{QNM}}
\def\Qnm#1{Quasi-Normal Mode#1}
\def\Qnms{Quasi-Normal Modes}
\def\ghp#1{Geroch--Held--Penrose#1 (GHP#1)\gdef\ghp{GHP}}
\def\eob#1{Effective One Body#1
  (EOB#1)\gdef\eob{EOB}}
\def\sws#1{spheroidal harmonics of spin weight -2#1}
\def\swy#1{spherical harmonics of spin weight -2#1}
\def\gw#1{gravitational wave#1}
\def\gwa#1{gravitational wave astronomy#1}
\def\pn#1{Post-Newtonian#1
 (PN#1)\gdef\pn{PN}}
\def\pnl#1{post-Newtonian-like#1
  (PN-like#1)\gdef\pnl{PN-like}}
\def\NR{{\text{NR}}}
\def\nr{Numerical Relativity
 (NR)\gdef\nr{NR}}
\def\pt{\bh{} perturbation theory}
\def\GOLS#1{\textit{greedy ordinary least-squares}#1}
\def\rd{ringdown}
\def\imr{inspiral-merger-ringdown}
\def\cbc#1{compact object coalescence#1}
\def\bbc#1{\bbh{} coalescence#1}
\def\pc#1{principle component#1}
\def\pca#1{principle component analysis#1
  (PCA#1)\gdef\pca{PCA}}
\def\svd#1{Singular Value Decomposition#1
  (SVD#1)\gdef\svd{SVD}}
\def\gs#1{Gram-Schmidt#1}
\newcommand{\y}[2]{ {_{#1}}Y_{#2} }
\def\sylm{ \y{s}{\ell m } }
\def\mo{\mathcal{D}}
\def\adjmo{{\mathcal{D}}^{\dagger}}
\def\yo{\mathcal{D}_Y}
\def\adjyo{{\mathcal{D}_Y}^{\hspace{-2pt}\dagger}}
\def\ro{\mathcal{D}_R}
\def\adjro{{\mathcal{D}_R}^{\hspace{-2pt}\dagger}}
\def\bo{\mathcal{D}_B}
\def\adjbo{{\mathcal{D}_B}^{\hspace{-2pt}\dagger}}
\def\so{\mathcal{D}_S}
\def\adjso{{\mathcal{D}_S}^{\hspace{-2pt}\dagger}}
\def\to{\mathcal{D}_T}
\def\adjto{{\mathcal{D}_T}^{\hspace{-2pt}\dagger}}
\def\adj#1{{#1}^{\dagger}}
\def\dadj#1{{#1}^{\ddag}}
\def\ethp{\eth}
\def\ethm{{\eth'}}
\def\A{{\L m}}
\def\a{{\alpha}}
\def\mcl{\mathcal{L}}
\def\mct{{\mathcal{T}}}
\def\mcv{{\mathcal{V}}}
\def\cmcv{{\mcv^*}}
\def\cmct{{\mct^*}}
\def\tmct{{\tilde{\mct}}}
\def\tmcv{{\tilde{\mcv}}}
\def\mclo{{\mathcal{L}_o}}
\def\mcto{{\mathcal{T}_o}}
\def\mcvo{{\mathcal{V}_o}}
\def\cmcvo{{{\mcv_o^*}}}
\def\cmcto{{{\mct_o^*}}}
\def\tmcto{{\tilde{\mct}_o}}
\def\tmcvo{{\tilde{\mcv}_o}}
\def\tmcl{\tilde{\mcl}}
\def\mcp{\mathcal{P}}
\def\mcq{\mathcal{Q}}
\def\amcl{\adj{\mcl}}
\def\cmcl{{\mcl^*}}
\def\sjk{{\sigma_{\lp\ell}}}
\def\mcD{\mathcal{D}}
\def\mcL{\mathcal{L}}
\def\mcT{\mathcal{T}}
\def\mcV{\mathcal{V}}
\def\mcP{\mathcal{P}}
\def\mcQ{\mathcal{Q}}
\def\Lo{ {\mathcal{K}} }
\def\I{{\mathbb{I}}}
\def\max{\mathrm{max}}

\def\gs{Gram-Schmidt}
\def\polys{polynomials}

\def\lMn{{{\ell \M n}}}
\def\lmn{{{\ell m n}}}
\def\lmin{{{\ell_\mathrm{min}}}}
\def\lpmn{{{\ell' m n}}}
\def\lpmnp{{{\ell' m n'}}}
\def\lm{{{\ell m}}}
\def\lpm{{{\ell' m}}}
\def\l{{{\ell}}}
\def\n{{\bar{n}}}
\def\lmbn{{{\ell m \n}}}
\def\lpmbn{{{\ell' m \n}}}
\def\lp{{{\ell'}}}
\def\pp{p}

\mathchardef\minus = "002D
\newcommand{\swY}[4][]{{}_{{}_{#2}}\!Y^{#1}_{#3}(#4)}
\newcommand{\swSH}[5][]{{}_{{}_{#2}}S^{#1}_{#3}(#4;#5)}
\newcommand{\swS}[5][]{{}_{{}_{#2}}S^{#1}_{#3}(#4;#5)}
\newcommand{\scA}[4][]{{}_{{}_{#2}}A^{#1}_{#3}(#4)}
\newcommand{\YSH}[3][]{\mathcal{A}^{#1}_{#2}(#3)}

\def\LMaster{ \mathcal{L}_{t r \theta \phi} }
\def\LMasterB{ \mathcal{L}_{t r u \phi} }
\def\rp{ r_{+} }
\def\rm{ r_{-} }

\def\rhs{right hand side}
\def\lhs{left hand side}
\def\te{\tk{'s} equation}

\def\L{\bar{\ell}}
\def\M{\bar{m}}
\def\LM{{\L\M}}
\def\Lop{\mathcal{L}_{\k}}

\newcommand{\brak}[2]{ \braket{#1}{#2} }
\newcommand*{\factor}{0.95} %
\newcommand*{\rscale}{1.3}

\newcommand{\hlgreen}[1]{\sethlcolor{green}\hl{#1}{\sethlcolor{yellow}}}
\newcommand{\hlyellow}[1]{\sethlcolor{yellow}\hl{#1}{\sethlcolor{yellow}}}
\newcommand{\hlblue}[1]{\sethlcolor{lightblue}\hl{#1}{\sethlcolor{yellow}}}
\newcommand{\hlred}[1]{\sethlcolor{lightred}\hl{#1}{\sethlcolor{yellow}}}
\newcommand{\hlpurple}[1]{\sethlcolor{lightpurple}\hl{#1}{\sethlcolor{yellow}}}

\newcommand{\qnms}{\qnm{s}}

\def\check#1{\red{#1}}
\def\new#1{\blue{#1}}
\def\changed#1{\underline{\textbf{\red{#1}}}}
\def\remove#1{\hlred{#1}}
\newcommand{\cw}{\tilde{\omega}}
\newcommand{\CW}{\tilde{\Omega}}
\newcommand{\CWr}{{\Omega}^{\mathrm{r}}}
\newcommand{\CWc}{{\Omega}^{\mathrm{c}}}
\newcommand{\SC}{\mathcal{K}}
\newcommand{\CC}{\mathcal{C}}
\newcommand{\SCr}{\mathcal{K}^{\mathrm{r}}}
\newcommand{\SCc}{\mathcal{K}^{\mathrm{c}}}
\newcommand{\lalapprox}{\texttt{MMRDNS}}
\def\jf{j_f}
\def\mf{M_f}
\newcommand{\LL}{\bar{l}}
\newcommand{\MM}{\bar{m}}
\def\gmvp#1{greedy-multivariate-polynomial#1
  (\texttt{GMVP}#1)\gdef\gmvp{\texttt{GMVP}}}
\def\gmvr#1{greedy-multivariate-rational#1
  (\texttt{GMVR}#1)\gdef\gmvr{\texttt{GMVR}}}

\def\PaperOne{\hyperlink{cite.London:202XP1}{Paper {I}}}
\def\PaperTwo{\hyperlink{cite.London:202XP2}{Paper {II}}}
\def\FigThreeA{Fig.~\hyperref[F3]{3a}}
\def\FigThreeB{Fig.~\hyperref[F3]{3b}}
\def\FigThreeC{Fig.~\hyperref[F3]{3c}}
\def\FigThreeD{Fig.~\hyperref[F3]{3d}}
\def\FigThreeE{Fig.~\hyperref[F3]{3e}}
\def\FigThreeF{Fig.~\hyperref[F3]{3f}}
\def\FigThreeG{Fig.~\hyperref[F3]{3g}}
\def\FigFourA{Fig.~\hyperref[F4]{4a}}
\def\FigFourB{Fig.~\hyperref[F4]{4b}}
\def\FigFourC{Fig.~\hyperref[F4]{4c}}
\def\ccHp#1{canonical confluent Heun polynomial#1}
\def\CcHp#1{Canonical confluent Heun polynomial#1}
\def\cHp#1{confluent Heun polynomial#1}
\def\CHp#1{Confluent Heun polynomial#1}
\def\cp#1{canonical polynomial#1}
\def\i{(\textit{i})}
\def\ii{(\textit{ii})}
\def\iii{(\textit{iii})}
\def\ci{\textit{i}}
\def\cii{\textit{ii}}
\def\ciii{\textit{iii}}
\def\monm#1{\langle\xi^{#1}\rangle}
\def\wrt{with respect to }
\def\pspm{{p_\star^\pm} }
\def\psp{{p_\star^+} }
\def\psm{{p_\star^-} }
\def\LcH{ \hat{L}{_{p}}^{(\tx{cH})} }
\def\CZero{{\tx{C}_0} }
\def\COne{{\tx{C}_1} }
\def\CTwo{{\tx{C}_2} }
\def\CThree{{\tx{C}_3} }
\def\CFour{{\tx{C}_4} }
\def\nnint{non-negative integer}

\def\bpar#1{\smallskip\smallskip\paragraph*{{#1}} }
\def\bparNoSkip#1{\paragraph*{\textbf{#1}}--~}
\def\iparNoSkip#1{\paragraph*{\textit{#1}}--~}
\def\ipar#1{\smallskip\smallskip\paragraph*{\textbf{\textit{#1}}}--~}
\def\tre{\tk{}'s radial equation}
\def\trp{the radial problem}
\renewcommand{\spin}{s}
\def\qnm#1{QNM#1}\def\pfr#1{PFR#1}\def\BL{Boyer--Lindquist}
\newcommand{\smeq}[1]{Eq.~(\ref{#1}) of the SM}
\newcommand{\smref}[1]{\ref{#1}}
\newcommand{\KCL}{King's College London, Strand, London WC2R 2LS, United Kingdom}
\newcommand{\UIB}{Departament de Fisica, Universitat de les Illes Balears, IAC3, Carretera Valldemossa km 7.5, E-07122 Palma, Spain}
\newcommand{\NBI}{Center of Gravity, Niels Bohr Institute, Blegdamsvej 17, 2100 Copenhagen, Denmark}
\newcommand{\UFABC}{Centro de Matem\'atica, Computa\c c\~ao e Cogni\c c\~ao, Universidade Federal do ABC (UFABC), 09210-170 Santo Andr\'e, S\~ao Paulo, Brazil}
\title{Regularizing black hole quasinormal modes from their boundary conditions}
\author{Lionel London} \email{lionel.london@kcl.ac.uk} \affiliation{\KCL}
\author{Marica Minucci} \email{marica.minucci@nbi.ku.dk} \affiliation{\NBI}
\author{Alex Vano-Vinuales}     \affiliation{\UIB}
\author{Melize Ferrus}          \affiliation{\KCL}
\author{Michelle Foucoin}       \affiliation{\KCL}
\author{Rodrigo Panosso-Macedo} \affiliation{\NBI}\affiliation{\UFABC}

\begin{abstract}
Perturbed black holes ring down with quasinormal modes, which are key to tests of gravity.
Yet the mode functions blow up at the horizon and infinity unless the gauge and tetrad are chosen with care.
We show that demanding one gauge and tetrad that regularize every mode reduces this to counting, and use it to find hyperboloidal gauges for thirteen black holes, two for the first time, with closed-form, well-behaved slices for Kerr--de~Sitter.
The results give ready-made gauges for simulations and apply to modified gravity when corrections only shift the horizon properties.
\end{abstract}
\maketitle
\ipar{Introduction}
Quasinormal modes (\qnm{s}) are the damped oscillations of perturbed \bh{s}~\cite{Vishv:1970,Kokkotas:1999bd,Konoplya:2011qq}, and their frequencies are of great interest for the search for new physics with \gw{s}~\cite{Berti:2005ys,Berti:2025hly}.
Increasingly, the \qnm{} \emph{functions} matter as well: for mode excitation, for bilinear forms and \orthog{}~\cite{Leung:PhysRevA.49.3057,London:2023aeo,GHSS2023,Minucci:2026dgo,London:2026khd}, for spectral stability~\cite{Jaramillo:2020tuu} and exceptional points~\cite{PanossoMacedo:2025xnf}.
Yet in \BL{} coordinates the \qnm{} functions of the \tk{} equation~\cite{Teukolsky:1973ha} diverge both at the event horizon and at spatial infinity~\cite{leaver85,Nollert:1992ifk}.
The divergence is not physical.
Surfaces of constant \BL{} time end at the bifurcation sphere and at spatial infinity.
They do not cross the future event horizon, $\mathcal{H}^+$, or reach future null infinity, $\mathscr{I}^+$, where the \qnm{} boundary conditions are imposed~\cite{Schmidt:1993rcx,Zenginoglu:2011jz,Ansorg:2016ztf}.
In addition, the Kinnersley tetrad is singular on $\mathcal{H}^+$~\cite{TeuPre74_3}.
Regular \qnm{} functions therefore require a choice of coordinates and of tetrad.
\par Two strategies exist.
The geometry-first (\textit{i.e.} hyperboloidal~\cite{Zenginoglu:2007jw,Zenginoglu:2011jz}) approach constructs slices that cross $\mathcal{H}^+$ and reach $\mathscr{I}^+$, together with a compactified radial coordinate and a tetrad of the conformally rescaled metric~\cite{Schmidt:1993rcx,Zenginoglu:2007jw,Zenginoglu:2011jz,Ansorg:2016ztf,PanossoMacedo:2019npm,PanossoMacedo:2023qzp,Gasperin2025}.
The equation-first approach~(\textit{e.g.} Teukolsky~\cite{TeuPre74_3} and Leaver~\cite{leaver85}) transforms the frequency-domain equations so that the boundary conditions are built into the solution~\cite{Cook:2014cta,London:2023aeo}.
The two were connected when Leaver's ansatz was recognized as the frequency-domain form of a particular hyperboloidal gauge, the Cauchy-fixing minimal gauge~\cite{Ansorg:2016ztf,PanossoMacedo:2018hab,PanossoMacedo:2019npm,Minucci:2024qrn}.
Constructing hyperboloidal foliations, however, strongly relies on the causal structure of each spacetime~\cite{Zenginoglu:2011jz,PanossoMacedo:2023qzp}.
\par In this Letter, we ask for a single gauge and tetrad that regularize every mode at once.
We show that this requirement turns the equation-first strategy into a constructive method, \textit{parameterized field regularization} (\pfr{}).
We use gauge and tetrad transformations whose parameters are tied to the singular points of the radial equation.
They act on that equation as similarity transformations~\cite{ronveaux1995heun}, so its singular exponents become affine in \pfr{} parameters.
What is new is the requirement that the resulting critical exponents be \textit{independent} of mode numbers, namely spin weight, $\spin$, $\omega$ and $m$~\cite{London:2023aeo}.

This yields a linear system whose solvability, decided by counting, defines \textit{strong} and \textit{weak geometric regularity}.
The solution of that system defines a \pfr{} gauge and tetrad.
\par \pfr{} uses the singular exponents of the field equations, their boundary conditions, and that mode numbers are conjugate to $t$, $\phi$ and the boost weight.
The \pfr{} gauge and tetrad are its output, not its input.
\par For Kerr, \pfr{} recovers the hyperboloidal Cauchy-fixing gauge~\cite{PanossoMacedo:2019npm}.
When applied to thirteen spacetimes, \pfr{} yields regularizing gauges in every case, including Kerr--Taub--NUT and Kerr--Sen, for which none was known.
For weakly regular fields, freedom in \pfr{} parameters can be used to require the spacelike, horizon-penetrating slices that \nr{} needs~\cite{Zenginoglu:2007jw,Vano-Vinuales:2015lhj,Seidel:1992vd}.
For Kerr--de~Sitter, this selects the \textit{corner-$L$} gauge: a closed-form gauge whose slices cross $\mathcal{H}^+$ and the future cosmological horizon, and end inside the black hole at the future timelike infinity of the other exterior, without crossing the Cauchy horizon.
Full derivations are given in a companion paper~\cite{London:2026bpv} and in the Supplemental Material (SM)~\cite{SM}.
\nocite{Sen:1992ua,Bernard:2016wqo,Holzegel:2013kna,Gannot:2014boa,Horowitz:1999jd,Dafermos:2017dbw,Cardoso:2017soq}%
The counting, the algorithm and the analysis of the slices are summarized in the \hyperref[sec:em]{\EM}.

\ipar{Parameterized transformations}
Consider a separable linear perturbation equation whose radial part reads
\begin{align}
    \label{p1}
    \psi''(r) \, + \, p(r)\,\psi'(r) \, + \, q(r)\,\psi(r) \; = \; 0 \; ,
\end{align}
with $p$ and $q$ rational in $r$, so that \eqn{p1} has at most one irregular singular point~\cite{ronveaux1995heun,Leaver:1986JMP,NIST:DLMF}.
Its singular points are $r_0=\infty$, which may be regular or irregular, and finite regular singular points $r_1,\dots,r_{N-1}$.
These include all roots of the \textit{horizon function} (the metric function whose roots are the horizon radii, $\Delta=r^2-2Mr+a^2$ for Kerr) and may include $r=0$.
Near $r_k$, solutions behave as $(r-r_k)^{\beta_k}$, and at an irregular $r_0$ (of rank one in all cases here) as $e^{\gamma r}\,r^{\delta}$.
The \qnm{} boundary conditions select one exponent at each boundary point.
These exponents depend on the mode numbers $\nu\in\{\spin,\omega,m\}$.
In cases of physical interest, $(r-r_k)^{\beta_k}$ and $e^{\gamma r}\,r^{\delta}$ diverge at physical boundaries, making the solutions \textit{irregular}.
\par \pfr{} changes the exponents with transformations of the same singular structure.
For each coordinate $z$ along which the spacetime is symmetric ($t$, and $\phi$ for rotating spacetimes), we set
\begin{align}
    \label{p2}
    d\tilde z \, = \, dz + h_z\,dr \; , \quad
    h_z \, = \, \alpha^{(z)}_0 + \sum_{k=1}^{N-1} \frac{\alpha^{(z)}_k}{r-r_k} \; ,
\end{align}
with $\alpha^{(z)}_0$ present only if $r_0$ is irregular. 
Henceforth, we call each $\alpha^{(z)}_k$ a \textit{height-function residue}, or simply a \textit{residue}.
At times, the residue may be denoted operationally, as in $\alpha_k^{(z)}=\mathrm{Res}_{r_k}(h_z)$.
\par In the hyperboloidal literature, the height function $H$ is defined by $\tilde t=t+H(r)$~\cite{Zenginoglu:2011jz,PanossoMacedo:2023qzp}.
Its derivative is $h_t=dH/dr$, so we call each $h_z$ a \textit{height-function derivative}.
Thus, under \eqn{p2}, a mode $e^{-i\omega t+im\phi}$ acquires a radial scaling factor $e^{i\omega\int h_t dr}=e^{i\omega\alpha^{(t)}_0 r}\prod_k(r-r_k)^{i\omega\alpha^{(t)}_k}$.
The same holds for $\phi$, with $i\omega\rightarrow-im$.
That \eqn{p2} affects the regularity of solutions is the central observation of the hyperboloidal approach~\cite{Zenginoglu:2011jz,Ansorg:2016ztf,PanossoMacedo:2023qzp}.
Concurrently, \eqn{p2} induces an overall rescaling (similarity transformation) of \eqn{p1}.
\par Similarly, a boost of the null tetrad, $\bm{\ell}\rightarrow\lambda\bm{\ell}$, $\bm{n}\rightarrow\lambda^{-1}\bm{n}$, with
\begin{align}
    \label{p3}
    \lambda(r) \; = \; \prod_{k=1}^{N-1}(r-r_k)^{(1-\kappa_k)/2} \; ,
\end{align}
multiplies a field of boost weight $c$ by $\lambda^{c}$~\cite{Chandrasekhar:1983mt}.
For the \tk{} functions, the spin and boost weights are equal, $c=\spin$~\cite{GHP:1973a,Teukolsky:1973ha}.
\par \Eqns{p2}{p3} define the \pfr{} class of transformations, which we assume throughout.
In this class, free parameters sit only at the singular points of the chosen master equation,
$h_z$ has simple poles, and $\lambda$ is a product of powers of $(r-r_k)$.
Using one boost for all spin weights is a convention (\sec{sm:assumptions}).
We note that constant-mean-curvature slices~\cite{Malec:2003dq,Tuite:2013hza} have non-rational $h_t$ and lie outside the \pfr{} class.
Similarly, $h_t$ of the ``radial-fixing gauge''~\cite{PanossoMacedo:2019npm} has a residue that is not a singular point, so also lies outside the \pfr{} class.
\par Under both transformations~(\ceqns{p2}{p3}), the singular exponents of the transformed field are affine in the mode numbers and in the parameters,
\begin{align}
    \label{p4}
    \beta_j \; = \; C_{0j} \, + \, \sum_{\nu} C_{\nu j}\,\nu \; ,
\end{align}
with $C_{\nu j}$ linear in $\alpha^{(z)}_k$ and $\kappa_k$.
Henceforth, \textit{uniqueness} of transformations means uniqueness within the \pfr{} class.
\ipar{Geometric regularity}
We now require that (\textit{i}) at every point where a boundary condition is imposed, the selected exponent be \textit{independent} of the mode numbers, \textit{i.e.} $C_{\nu j}=0$; 
(\textit{ii}) the remaining constants vanish at horizons, $C_{0j}=0$, and at $r_0$ give a mode-independent falloff ($r^{-1}$ for Kerr);
(\textit{iii}) the selected Frobenius series then has no logarithms (\hyperref[em:regularity]{\EM}), and 
(\textit{iv}) each mode number couples only to its own parameters: $\spin$ to the tetrad parameters $\kappa_k$, $\omega$ to $h_t$, and $m$ to $h_\phi$.
The linear system therefore splits into one block per gauge symmetry and one tetrad block.
The \pfr{} parameters are then fixed so that the resulting field is regular where physical boundary conditions are imposed: 
If there are two boundary conditions, then two of $\alpha^{(z)}_k$ are constrained.
\par We call a field \textit{geometrically regular} if every block is consistent.
It is \textit{strongly} so if the parameters are unique, and \textit{weakly} so if some remain free.
Per gauge block, the number of free parameters is
\begin{align}
    \label{p5}
    n_\mathrm{free} \; = \; n_r + n_i - n_b - n_\infty\,(1+n_i) \; ,
\end{align}
where $n_r$ counts finite regular singular points, $n_b$ the boundary conditions imposed at them, and $n_i,n_\infty\in\{0,1\}$ indicate whether $r_0$ is irregular and whether it carries a boundary condition.
The tetrad block has $n_r-n_b-n_\infty$ free parameters (\hyperref[em:counting]{\EM}).
A block with $n_\mathrm{free}<0$ is generically inconsistent (no such cases are found in this work).
Note that these counts (and thus geometric regularity) may be determined before gauge and tetrad are chosen.
\par For a geometrically regular field, the regularized solution is $\psi=\eta f$, with $\eta$ fixed by the selected exponents and $f$ regular at the boundary points.
That is, $f$ is analytic at all singular points, as defined by Leaver's series~\cite{Leaver:1986JMP}.
That series converges absolutely only at the \qnm{} frequencies, $\omega$, and the natural function class is Gevrey regular~\cite{Gajic:2019qdd,Gajic:2024xrn}.
\par \pfr{} therefore provides no new mode functions.
Instead, it decides whether a single gauge and tetrad can regularize every mode at once.
The resulting \pfr{} gauge and tetrad then give the result a spacetime interpretation (the steps are listed in Algorithm~\ref{alg:pfr}, \hyperref[alg:pfr]{\EM}).

\ipar{Kerr} We now treat Kerr as a validation case.
The radial \tk{} equation has regular singular points at the horizons $r_\pm$ (\textit{i.e.} the roots of $\Delta=r^2-2Mr+a^2$), and an irregular one at infinity.
Boundary conditions are imposed at $\rp$ (ingoing) and at infinity (outgoing), not at $\rm$.
With $z\in\{t,\phi\}$, \eqn{p5} gives $n_\mathrm{free}=2+1-1-2=0$ for each gauge block, and the tetrad block is likewise complete.
Kerr \qnm{s} are therefore strongly geometrically regular.
\par The eight constraints on the eight parameters, $\alpha^{(t)}_{0}$, $\alpha^{(t)}_{\pm}$, $\alpha^{(\phi)}_{0}$, $\alpha^{(\phi)}_{\pm}$ and $\kappa_\pm$ (\sec{sm:kerr}), give $\kappa_+=\kappa_-=-1$, and
\begin{subequations}
\label{p6}
\begin{align}
    h_t(r) \; &= \; -1 \, + \, \frac{1/(2\varkappa_{\rp})}{r-\rp} \, - \, \frac{2M+1/(2\varkappa_{\rp})}{r-\rm} \; , \label{p6a}
    \\
    h_\phi(r) \; &= \; \frac{\Omega_{\rp}}{2\varkappa_{\rp}}\left(\frac{1}{r-\rp}-\frac{1}{r-\rm}\right) \; = \; \frac{a}{\Delta} \; , \label{p6b}
\end{align}
\end{subequations}
where $\varkappa_{\rp}$ and $\Omega_{\rp}$ are the surface gravity and angular velocity of the event horizon (\ceqn{eq:kappa-Omega}).
Since $m$ does not enter the exponential rate, $\alpha^{(\phi)}_0=0$.
The resulting radial function is proportional to $f(r)/r$.
Since $f$ is analytic between $r_+$ and $r\rightarrow \infty$, the net field is regular.
\par \Eqns{p6a}{p6b} define the Cauchy-fixing minimal-gauge coordinates~\cite{PanossoMacedo:2019npm}, as expected from Leaver's ansatz~\cite{leaver85,Ansorg:2016ztf,PanossoMacedo:2019npm}.
The \pfr{} tetrad, which is the Kinnersley tetrad boosted by $\Delta$, is a tetrad of the physical metric (its relation to the hyperboloidal tetrad is in Ref.~\cite{London:2026bpv}).
Equivalently, the \pfr{} field is, up to a constant, the spin-$\spin$ field in the ``dagger'' tetrad of \tk{} and Press~\cite{TeuPre74_3}.

\ipar{Survey}
We have applied \pfr{} to thirteen stationary, sub-extremal black holes (\ctbl{tab:summary}): twelve with exact perturbation equations, and Kerr--Newman, for which we use the approximate equation of Dudley and Finley~\cite{DudleyFinley:1979}.
We use \tk{}-type equations of symbolic spin weight $\spin$, except for Kerr--Sen, BTZ, Myers--Perry and Tangherlini, for which we use the scalar wave equation (massive for BTZ).
On the non-vacuum backgrounds, these describe test fields.
In each case, the gauge and tetrad were constructed explicitly and checked on the transformed radial equation.
The counting of \eqn{p5} agrees with the rank of the explicit constraints (\sec{sm:survey}).

\par Five spacetimes are strongly geometrically regular: Kerr, Kerr--Newman, Kerr--Taub--NUT, Kerr--Sen and Reissner--Nordstr\"om.
They share the singular structure of Kerr, and their height-function derivatives take the form of \eqn{p6}.
The remaining eight are weakly geometrically regular.
Their radial equations have additional singular points without boundary conditions.
Examples are the negative root of the horizon function in de~Sitter, henceforth $r_n$, its complex roots in anti-de~Sitter, $r=0$, and the mirror roots $-r_\pm$ in three and five dimensions.
Between one (Tangherlini) and nine (Myers--Perry) parameters then remain free.
Any values of them regularize the modes, and in every case at least one choice gives spacelike slices (\ctbl{tab:summary}).
\par In all cases, the residues of the height-function derivatives at the event horizon take the Kerr form: $1/(2\varkappa_{\rp})$ for $h_t$ and $\Omega_{\rp}/(2\varkappa_{\rp})$ for each azimuthal height-function derivative.
Here $\varkappa_{\rp}$ and $\Omega_{\rp}$ are the surface gravity and angular velocity of each spacetime (\ceqn{eq:kappa-Omega-gen-rp}).
At a cosmological horizon the residue of $h_t$ is $1/(2\varkappa_{r_c})$, with $\varkappa_{r_c}>0$ the magnitude of its surface gravity (\ceqn{eq:kappa-Omega-gen-rc}).
These are the residues of an advanced time at $\mathcal{H}^+$ and of a retarded time at a cosmological horizon.
At null infinity, an irregular point with no residue, $h_t$ matches a retarded time through its constant term and the sum of its residues, which cancel the linear and logarithmic terms of $r_*$.
Every gauge that \pfr{} produces therefore crosses the event horizon and reaches the outer boundary of the \qnm{} problem (for Kerr--Taub--NUT, away from the axis).
\par For weakly regular fields we default to the \textit{zero-residue choice}: the free residues are set to zero, except where the power law at infinity needs a compensating residue (\hyperref[em:survey]{\EM}, \ctbl{T:survey-gauge}). 
\par \ctbl{tab:summary} compares the resulting height-function derivatives with the prior literature.
They coincide with known ones for Kerr, Reissner--Nordstr\"om~\cite{PanossoMacedo:2018hab} and Schwarzschild--anti-de~Sitter~\cite{Boyanov:2023qqf}.
For Kerr--Taub--NUT and Kerr--Sen, we are not aware of any prior regularizing gauge.
For Kerr--de~Sitter and Myers--Perry, the prior gauges are built with cut-off functions~\cite{Dyatlov:2010hq,Hintz:2016gwb,Peters:2026ofa}, and ours are the first in closed form.
The remaining six spacetimes already had closed-form regularizing gauges, and \pfr{} gives new slicings of them.
For Kerr--Newman, the new gauge is the Cauchy-fixing counterpart of the radial-fixing gauge of Refs.~\cite{Arcos:2026eis,Destounis:2026qne}.
For Tangherlini, it is the average of the in-out and out-in minimal gauges of Ref.~\cite{PanossoMacedo:2023qzp}.
For Schwarzschild-- and Reissner--Nordstr\"om--de~Sitter, the new gauges lack the residues at $r_n$ and $r=0$ of those in Refs.~\cite{Sarkar:2023rhp,Destounis:2023nmb,Zhou:2025xta,PanossoMacedo:2023qzp}.
For Kerr--anti-de~Sitter and BTZ, they have spacelike slices in place of ingoing null ones~\cite{Cardoso:2013pza,Natsuume:2020snz}.
\par All the slices are spacelike in the exterior, except for the zero-residue choice in Kerr--de~Sitter and near the Misner strings of Kerr--Taub--NUT (\ctbl{tab:summary}).
In those cases, relaxing the zero-residue choice provides additional flexibility.

\begin{table*}[t]
    \centering
    \footnotesize
    \renewcommand{\arraystretch}{1.15}
    \setlength{\tabcolsep}{4pt}
    \begin{tabular}{@{}l c l c c c c c@{}}
        \hline\hline
        Spacetime & Regularity & Prior regularizing gauge & Type & This work & Spacelike & Status & $\spin$ \\
        \hline
        Kerr & strong & Ref.~\cite{PanossoMacedo:2019npm}, Eqs.~(14), (28), (71) & H & \eqn{p6} & yes & Known & $\spin$ \\
        Kerr--Newman (Dudley--Finley) & strong & Ref.~\cite{Arcos:2026eis}, Eq.~(2)$^{a}$ & H & \ctbl{T:survey-gauge} & yes & New slicing & $\spin$ \\
        \rowcolor{newgauge}Kerr--Taub--NUT & strong & --- &  & \ctbl{T:survey-gauge} & yes$^{b}$ & \textit{\textbf{First}} & $\spin$ \\
        \rowcolor{newgauge}Kerr--Sen & strong & --- &  & \ctbl{T:survey-gauge} & yes & \textit{\textbf{First}} & $0$ \\
        Reissner--Nordstr\"om & strong & Ref.~\cite{PanossoMacedo:2018hab}, Eqs.~(137)--(139) & H & \ctbl{T:survey-gauge} & yes & Known & $\spin$ \\
        \rowcolor{newgauge}Kerr--de~Sitter & weak & Ref.~\cite{Dyatlov:2010hq}, Sec.~1, after Eq.~(1.3) & C & \ctbl{T:survey-gauge} & partly$^{c}$ & \textit{\textbf{Closed form}} & $\spin$ \\
        \rowcolor{newgauge}\quad (corner-$L$ gauge) &  &  &  & \eqn{p9} & yes & \textit{\textbf{Closed form}} &  \\
        Schwarzschild--de~Sitter & weak & Ref.~\cite{Sarkar:2023rhp}, Eqs.~(2.23), (2.48), (2.62) & H & \ctbl{T:survey-gauge} & yes & New slicing & $\spin$ \\
        Reissner--Nordstr\"om--de~Sitter & weak & Ref.~\cite{Destounis:2023nmb}, Eqs.~(7), (14) & H & \ctbl{T:survey-gauge} & yes & New slicing & $\spin$ \\
        Kerr--anti-de~Sitter & weak & Ref.~\cite{Cardoso:2013pza}, Eq.~(2.15) & N & \ctbl{T:survey-gauge} & yes & New slicing & $\spin$ \\
        Schwarzschild--anti-de~Sitter & weak & Ref.~\cite{Boyanov:2023qqf}, Eqs.~(13)--(16) & H & \ctbl{T:survey-gauge} & yes & Known & $\spin$ \\
        BTZ (3D) & weak & Ref.~\cite{Natsuume:2020snz}, Eq.~(2.9)$^{d}$ & N & \ctbl{T:survey-gauge} & yes & New slicing & $0$ \\
        \rowcolor{newgauge}Myers--Perry (5D) & weak & Ref.~\cite{Peters:2026ofa}, Eqs.~(5.4)--(5.6)$^{e}$ & C & \ctbl{T:survey-gauge} & yes & \textit{\textbf{Closed form}} & $0$ \\
        Tangherlini (5D) & weak & Ref.~\cite{PanossoMacedo:2023qzp}, Eq.~(136) & H & \ctbl{T:survey-gauge} & yes & New slicing & $0$ \\
        \hline\hline
    \end{tabular}
    \caption{The thirteen spacetimes treated (Kerr--de~Sitter has two rows, one per gauge), with their geometric regularity, one prior regularizing gauge (if any), and the height-function derivatives obtained here.
    For weakly regular fields, our height-function derivatives are in the zero-residue choice, and for Kerr--de~Sitter also in the corner-$L$ gauge; closed forms are in \sec{sm:survey}.
    The fourth column classifies that gauge: H, hyperboloidal (minimal gauge); N, ingoing null (Eddington--Finkelstein type); C, horizon-penetrating slices built with cut-off functions.
    The sixth column states whether the slices $\tilde t=$ const are spacelike throughout the exterior, checked on parameter grids.
    Status: \textit{\textbf{First}}, no prior regularizing gauge known; \textit{\textbf{Closed form}} (shaded, like \textit{\textbf{First}}), prior gauges use cut-off functions; ``New slicing'', different slices (not a constant shift of $\tilde t$) where a closed-form gauge existed; ``Known'', a prior gauge recovered.
    The last column gives the spin weight: a symbolic $\spin$ for \tk{}-type equations, or $0$ for the scalar wave equation (massive for BTZ).
    The basis for each entry is given in \sec{sm:survey}.
    $^{a}$Constructed for the coupled gravito-electromagnetic perturbations rather than for the Dudley--Finley equation.
    On Reissner--Nordstr\"om, Kerr--Newman and Kerr--Sen (Einstein frame), these are test fields.
    $^{b}$Away from the Misner strings on the symmetry axis, near which every surface of constant $t$ is timelike, whatever the height-function derivative.
    $^{c}$The zero-residue choice is timelike in part of the exterior for $a/M\gtrsim0.90$--$1.02$, depending on $\Lambda$ (\textit{e.g.}, $1.216<r/M<2.842$ at $a/M=0.995$, $\Lambda M^2=0.03$).
    The corner-$L$ gauge is spacelike throughout.
    $^{d}$Ingoing coordinates for rotating BTZ. For non-rotating BTZ, our gauge reduces to that of Ref.~\cite{Carballo:2024kbk}, where regular \qnm{} functions were obtained.
    $^{e}$Horizon-penetrating slices that are asymptotically null at large $r$, constructed with cut-off functions and not given in closed form.}
    \label{tab:summary}
\end{table*}

\ipar{A weakly regular example: Kerr--de~Sitter}
Weak regularity guarantees regular \qnm{} functions, but not, by itself, a hyperboloidal foliation.
For Kerr--de~Sitter, $\Delta_r=(r^2+a^2)(1-\Lambda r^2/3)-2Mr$ has four real roots, $r_n<0<\rm<\rp<r_c$, and infinity is a regular singular point.
Boundary conditions are imposed at $\rp$ and at the cosmological horizon $r_c$, so the residues of $h_t$ at $\rm$ and $r_n$ are free:
\begin{align}
    \label{p7}
    h_t \, = \, \frac{1/(2\varkappa_{\rp})}{r-\rp} + \frac{1/(2\varkappa_{r_c})}{r-r_c} + \frac{\alpha^{(t)}_-}{r-\rm} + \frac{\alpha^{(t)}_n}{r-r_n} \; .
\end{align}
In \eqn{p7}, the residues of $h_t$ at $\rm$ and $r_n$ are $\alpha^{(t)}_-$ and $\alpha^{(t)}_n$, respectively.
Since the regularized exponents at $\rp$ and $r_c$ are fixed by the boundary conditions, the residues $\alpha^{(t)}_-$ and $\alpha^{(t)}_n$ do not affect the regularity of the \qnm{} functions.
Instead, they control the causal character of spacetime slices.
\par A slice $\tilde t=$ const is spacelike where its normal, $d\tilde t=dt+h_t\,dr$, is timelike.
Outside the horizons, the slice must then be flatter than the local light cone, and between the horizons steeper
(\hyperref[em:spacelike]{\EM}, \ceqn{eq:em-q}).
\par
\begin{figure*}[t]
    \centering
    \includegraphics[width=\textwidth]{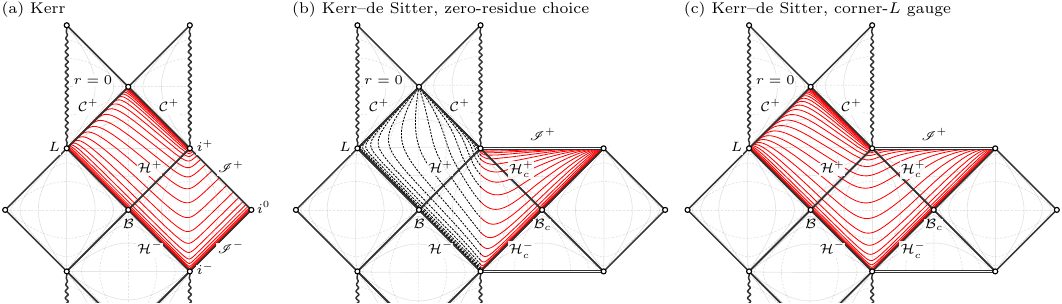}
    \caption{Carter--Penrose diagrams ($a/M=0.995$, symmetry-axis quotient) with surfaces of constant time, $\tilde t=t+\int h_t\,dr=$ const (red, \ceqn{p2}).
    $\mathcal{H}^{\pm}$ and $\mathcal{H}_c^{\pm}$ are the event and cosmological horizons, $\mathcal{B}$ and $\mathcal{B}_c$ their bifurcation surfaces, $\mathcal{C}^+$ the Cauchy horizon, $\mathscr{I}^+$ future null infinity.
    (a) Kerr, \pfr{} gauge ($\varsigma=2\rp/\rm-1=1.44$): the slices are hyperboloidal.
    Inside the black hole, they all end at $L$.
    (b) Kerr--de~Sitter ($\Lambda M^2=0.03$), zero-residue choice ($\varsigma=0$): the slices are timelike (black, dashed) for $1.216<r/M<2.842$ and between the horizons, and end at the inner bifurcation sphere.
    (c) Kerr--de~Sitter, corner-$L$ gauge, \eqn{p9} ($\varsigma=1.86$): the slices are spacelike in the exterior and between the horizons and end at $L$, as for Kerr.
    }
    \label{fig:kds}
\end{figure*}

 The zero-residue choice, $\alpha^{(t)}_-=\alpha^{(t)}_n=0$ (\cfig{fig:kds}b), gives slices that are timelike in part of the exterior and throughout the region between the horizons.
It therefore cannot be used for a Cauchy evolution in \nr{}~\cite{Pretorius:2005gq,Baker:2005vv,Bruegmann:2006at}.
However, requirements beyond \qnm{} regularity can be added to select slices with qualitatively different properties in the \bh{} interior.
\par Inside the black hole, where no boundary condition is imposed, the ratio $\varsigma=\alpha^{(t)}_-/\mathrm{Res}_{\rm}(dr_*/dr)$ decides where the slices accumulate (\hyperref[em:slice-ends]{\EM}).
Near $\rm$, $\tilde t\simeq t+\varsigma r_*$.
For $\varsigma>1$, every slice therefore runs to the same corner $L$ of the region between the horizons without crossing the Cauchy horizon $\mathcal{C}^+$ (\hyperref[em:slice-ends]{\EM}).
This corner is the future timelike infinity of the other exterior.
For Kerr, the condition at $\mathscr{I}^+$ fixes $\varsigma=2\rp/\rm-1>1$ (\cfig{fig:kds}a).
The zero-residue choice has $\varsigma=0$, and its slices end at the inner bifurcation sphere instead (\cfig{fig:kds}b).
At each $(r,\theta)$, the spacelike condition is linear in $(\alpha^{(t)}_-,\alpha^{(t)}_n)$, so the allowed residues form a convex region.
For $1<\varsigma<\varsigma_{\max}$, $\alpha^{(t)}_n$ lies in a single window.
Here $\varsigma_{\max}=6.1$ for $a/M=0.995$, $\Lambda M^2=0.03$, and $\varsigma_{\max}\ge1.48$ over the $(a,\Lambda)$ plane (\sec{sm:kds}).
Taking Kerr's $\varsigma$, evaluated with the Kerr--de~Sitter horizons, and the residue of $dr_*/dr$ at $r_n$ gives what we call the \textit{corner-$L$ gauge},
\begin{align}
    \label{p9}
    h_t \, = \, \frac{dr_*}{dr} \, + \, \frac{1}{\varkappa_{r_c}(r-r_c)} \, - \, \frac{\rp-\rm}{\varkappa_{\rm}\,\rm\,(r-\rm)} \; ,
\end{align}
with $dr_*/dr=\Xi(r^2+a^2)/\Delta_r$, $\Xi=1+\Lambda a^2/3$, and $\varkappa_{\rm}>0$ the magnitude of the surface gravity of the inner horizon.
\par Over the sub-extremal $(a,\Lambda)$ plane (\sec{sm:kds}), its slices are spacelike in the exterior and between the horizons, at every polar angle, and end at $L$ (\cfig{fig:kds}c).
They therefore form a horizon-penetrating hyperboloidal foliation in closed form, whose slices never reach $\mathcal{C}^+$ or the singularity.
The corner-$L$ gauge thus excises the \bh{} singularity, a standard step in numerical evolutions~\cite{Seidel:1992vd}.
The corner-$L$ $h_t$ needs none of the cut-off functions of earlier Kerr--de~Sitter gauges~\cite{Vasy:2010kma,Hintz:2016gwb}.
\par The corner-$L$ gauge is one convenient member of the allowed region, not the only one.
It shows how additional requirements turn the residual freedom of weak regularity into a selection tool.
Requiring instead spacelike slices beyond $\mathcal{C}^+$, down to the ring singularity, forces $\varsigma=1$ and fixes both residues (the ring gauge, \sec{sm:kds}).

\ipar{Discussion}
For Kerr--de~Sitter, we have found a horizon-penetrating hyperboloidal foliation in closed form, the corner-$L$ gauge of \eqn{p9}.
Its slices are spacelike in the exterior and between the horizons, and inside the black hole they end at the corner $L$, without reaching the Cauchy horizon or the singularity.
This gauge follows from \pfr{}, which reduces the regularization of \qnm{} functions to linear algebra on the singular exponents of the radial equation and their boundary conditions.
For Kerr, \pfr{} recovers the hyperboloidal Cauchy-fixing gauge.
For the other spacetimes, it supplies regularizing gauges that cross the event horizon and reach the outer boundary of the \qnm{} problem, including the first for Kerr--Taub--NUT and Kerr--Sen and the first in closed form for Kerr--de~Sitter and Myers--Perry.
It also gives a counting criterion for when these gauges are unique.
Its height-function derivatives are rational, with residues set by the surface gravities and angular velocities of the boundary horizons.
This makes them convenient for frequency-domain work~\cite{Ansorg:2016ztf,Jaramillo:2020tuu,Ripley:2022ypi,Destounis:2021lum} and, where the slices are spacelike, for time-domain work~\cite{Zenginoglu:2011jz,Vano-Vinuales:2015lhj}.

\par Three questions remain open.
First, for weakly regular fields the boundary conditions do not fix the gauge.
For Kerr--de~Sitter, there are many gauges whose spacelike slices are qualitatively similar to those of Kerr.
The corner-$L$ gauge is one of many.
Whether a criterion of this kind fixes the residual freedom uniquely, and how it carries over to the other weakly regular cases, is left to future work.
Second, separated equations for the coupled perturbations of Kerr--Newman were obtained only recently~\cite{KNsep:2609.33661,KNsep:2610.07142,Motohashi:2610.10529}.
Whether \pfr{} applies to them is open.
Third, consider theories beyond general relativity.
For Kerr in higher-derivative gravity~\cite{Cano:UniversalTeukolsky,Cano:HDGQNMs}, gauge and tetrad choices of the \pfr{} type modify residues of the (normal form) radial equation's potential~\cite{kossovskiy2018normal}.
They can therefore adapt to the corrections, but not remove them~\cite{London:2026bpv}.
If the corrections only shift the horizon radii, surface gravity and angular velocity, \pfr{} applies with the corrected values.
These values must then be kept non-perturbatively, since expanding the exponents about general relativity generates logarithms that spoil regularity~\cite{Cano:UniversalTeukolsky,Chung:METRICSsGB}.
If instead the corrections make the exponents non-affine in the mode numbers, or add singular points with boundary conditions, a mode-independent regularizing gauge is no longer guaranteed.
The singular exponents of the corrected radial equation thus decide, through \pfr{}, whether a modified theory admits regular \qnm{} functions in a single spacetime gauge.

\raggedbottom%
\begin{acknowledgments}
\ipar{Acknowledgments}
The authors thank Alejandro Cárdenas-Avendaño, Bernard Whiting, Aaron Zimmermann and Hengrui Zhu for supportive discussions. 
L.L.\ was funded at King's College London by the Royal Society {URF{\textbackslash}R1{\textbackslash}211451}.
L.L. also acknowledges the 2023 Sustainable Tourism Annual Plan via Programa de Foment a la Recerca ITS2023-086.
M.M.\ is supported by the European Union's Horizon Europe 2024 research and innovation programme under the Marie Sklodowska-Curie grant agreement No.~101154525.
The Center of Gravity is a Center of Excellence funded by the Danish National Research Foundation under grant No.~DNRF184.
M.Fo.\ was funded at King's College London by Royal Society enhancement grant {RF{\textbackslash}ERE{\textbackslash}210040} and by the King's College London department of physics.
R.P.M.\ acknowledges support from the Villum Investigator program supported by the VILLUM Foundation (grant no.\ VIL37766) and the DNRF Chair program (grant no.\ DNRF162) by the Danish National Research Foundation.
This study was financed, in part, by the São Paulo Research Foundation (FAPESP), Brasil.
Process Number 2026/04088-0.
A.V.V.\ was supported by the CAIB Talent J\'unior program (TALJUN\_24) and by the Vicenç Mut program (POSTDOC2024\_20, funded by the Ministry of Education and Universities and by the European Union ESF+).
Also by the Programa de Foment de la Recerca i la Innovació de la UIB 2024-2026 (supported by ITS2023-086); the Spanish Agencia Estatal de Investigación grants PID2022-138626NB-I00, RED2024-153978-E, RED2024-153735-E, funded by MICIU/AEI/10.13039/501100011033 and the ERDF/EU; and the CAIB via project PRD2025\_[099/100] and via the Conselleria d'Educació i Universitats with EU funds - European Regional Development Fund (ERDF) (SINCO2022/18146).
M.Fe.\ was supported by UK Science and Technology Facilities Council grant ST/Y509280/1.

\end{acknowledgments}
\ipar{Data availability}
The \textit{Mathematica} notebooks and \textit{Python} scripts used in this work are available from the corresponding author upon reasonable request.
\ipar{Use of generative AI}
All key physical and mathematical insights were accomplished by the authors.
Generative-AI tools (Anthropic's Claude Opus~4.7--5.6) were used during this work to assist with manuscript preparation, code review, and the development and debugging of parts of the validation and test infrastructure.
We followed the polycritical method~\cite{London:2026ai}, with AI use limited to activities I--IV of its taxonomy (\textit{i.e.} AI was not used for conjecture and refutation).
All AI-assisted code and text were independently inspected and validated by the authors.
The authors take full responsibility for the content of this work.

\bibliographystyle{apsrev4-2}
\bibliography{references.bib}

\clearpage
\phantomsection\label{sec:em}
\section*{End Matter}

\begin{table*}[t]
    \centering
    \small
    \renewcommand{\arraystretch}{1.25}
    \begin{tabular}{@{}l c l l l@{}}
        \hline\hline
        Spacetime & $\alpha^{(t)}_0$ & Further residues of $h_t$ & Further residues of $h_\phi$ & $\kappa_k=-1$ at ($\lambda$) \\
        \hline
        Kerr & $-1$ & $\rm$: $-2M-1/(2\varkappa_{\rp})$ & $\rm$: $-\Omega_{\rp}/(2\varkappa_{\rp})$ & $\rp$, $\rm$ \;\; ($\Delta$) \\
        Kerr--Taub--NUT & $-1$ & $\rm$: $-2M-1/(2\varkappa_{\rp})$ & $\rm$: $-\Omega_{\rp}/(2\varkappa_{\rp})$ & $\rp$, $\rm$ \;\; ($\Delta$) \\
        Kerr--Sen & $-1$ & $\rm$: $-2M-1/(2\varkappa_{\rp})$ & $\rm$: $-\Omega_{\rp}/(2\varkappa_{\rp})$ & --- \\
        Reissner--Nordstr\"om & $-1$ & $\rm$: $-2M-1/(2\varkappa_{\rp})$ & --- & $\rp$, $\rm$ \;\; ($\Delta$) \\
        Kerr--de~Sitter & --- & $r_c$: $1/(2\varkappa_{r_c})$ & $r_c$: $\Omega_{r_c}/(2\varkappa_{r_c})$ & $\rp$, $\rm$ \;\; ($(r-\rp)(r-\rm)$) \\
        Schwarzschild--de~Sitter & --- & $r_c$: $1/(2\varkappa_{r_c})$ & --- & $\rp$, $0$ \;\; ($r(r-\rp)$) \\
        Reissner--Nordstr\"om--de~Sitter & --- & $r_c$: $1/(2\varkappa_{r_c})$ & --- & $\rp$, $\rm$ \;\; ($(r-\rp)(r-\rm)$) \\
        Kerr--anti-de~Sitter & --- & $\rm$: $-1/(2\varkappa_{\rp})$ & $\rm$: $-\Omega_{\rp}/(2\varkappa_{\rp})$ & $\rp$, $\rm$ \;\; ($(r-\rp)(r-\rm)$) \\
        Schwarzschild--anti-de~Sitter & --- & $0$: $-1/(2\varkappa_{\rp})$ & --- & $\rp$, $0$ \;\; ($r(r-\rp)$) \\
        BTZ & --- & $\rm$: $-1/(2\varkappa_{\rp})$ & $\rm$: $-\Omega_{\rp}/(2\varkappa_{\rp})$ & --- \\
        Myers--Perry (5D) & $-1$ & $\rm$: $-1/(2\varkappa_{\rp})$ & $\rm$: $-\Omega^{(i)}_{\rp}/(2\varkappa_{\rp})$ & --- \\
        Tangherlini (5D) & $-1$ & $0$: $-1/(2\varkappa_{\rp})$ & --- & --- \\
        \hline\hline
    \end{tabular}
    \caption{Regularizing gauges and tetrads of the survey, in the zero-residue choice described above.
    In every case, the residue of $h_t$ at the event horizon is $1/(2\varkappa_{\rp})$, and that of each azimuthal height-function derivative is $\Omega_{\rp}/(2\varkappa_{\rp})$.
    Here $\varkappa_{\rp}$ and $\Omega_{\rp}$ are the surface gravity and angular velocity of the event horizon of each spacetime.
    The table lists the constant term $\alpha^{(t)}_0$ (``---'' where the point at infinity is regular and $\alpha^{(t)}_0$ is absent) and the remaining non-zero residues.
    At the cosmological horizon, $\varkappa_{r_c}>0$ denotes the magnitude of its surface gravity.
    For Myers--Perry, there are two azimuthal height-function derivatives, $h_{\phi_1}$ and $h_{\phi_2}$, with angular velocities $\Omega^{(i)}_{\rp}$, $i\in\{1,2\}$.
    The last column lists the points at which the tetrad parameter is $\kappa_k=-1$ (all other $\kappa_k=1$) and the resulting boost function $\lambda$ of \eqn{p3}.
    A dash marks scalar fields, for which there is no tetrad.}
    \label{T:survey-gauge}
\end{table*}
\phantomsection\label{em:counting}
\ipar{Counting}
Each mode number enters the selected exponents only through its own parameters: the spin weight through the $\kappa_k$, and a gauge mode number conjugate to $z$ through $h_z$.
The conditions $C_{\nu j}=0$ therefore split into one block per symmetry and one tetrad block.
In a gauge block, three kinds of condition arise.
First, a boundary condition at a finite point $r_j$ fixes $\alpha^{(z)}_j$ alone, since only the pole at $r_j$ contributes to the exponent there.
Second, if $r_0$ is irregular and carries a boundary condition, the exponential rate fixes $\alpha^{(z)}_0$.
Third, if $r_0$ carries a boundary condition, the power law there fixes $\sum_k\alpha^{(z)}_k$, which must be met by the residues at points without boundary conditions.
A gauge block thus has $n_r+n_i$ parameters and $n_b+n_\infty(1+n_i)$ conditions, and, when consistent, the $n_\mathrm{free}$ free parameters of \eqn{p5}.
The tetrad block has the same structure without $\alpha^{(z)}_0$.
With $e_j$ the coefficient of $\spin$ in the \BL{} exponent at boundary point $j$, its conditions read
\begin{align}
    \label{eq:em-tetrad}
    e_j + \tfrac{1}{2}\left(1-\kappa_j\right) &= 0 \;\; (r_j\ \mathrm{finite}) \; , \nonumber \\
    e_0 + \tfrac{1}{2}\sum_{k}\left(1-\kappa_k\right) &= 0 \;\; (r_0) \; ,
\end{align}
so that, when consistent, it has $n_r-n_b-n_\infty$ free parameters.
For Kerr, $e_+=-1$ gives $\kappa_+=-1$, and $e_0=-2$ then gives $\kappa_-=-1$, \textit{i.e.}, $\lambda=\Delta$.
\begin{algorithm}[t]
\caption{The steps of \pfr{}, numbered as in the flow chart (\fig{fig:flow} of the SM) and the companion paper~\cite{London:2026bpv}.}
\label{alg:pfr}
\small\leftskip=0pt \rightskip=0pt \parfillskip=0pt plus 1fil \parindent=0pt
\textit{Input.} A radial equation, \eqn{p1}, with mode numbers $\nu\in\{\spin,\omega,m\}$, and its boundary conditions (for \qnm{s}, ingoing at $\mathcal{H}^+$ and outgoing at $\mathscr{I}^+$ or at $r_c$).
\smallskip

\textit{Counting, before the steps.} Read off the singular points of \eqn{p1} and the points that carry boundary conditions.
\Eqn{p5} then gives the number of free parameters of each gauge block, and $n_r-n_b-n_\infty$ gives that of the tetrad block.
If any count is negative, the field is generically not geometrically regular.
Otherwise, the field is expected to be strongly regular if every count is zero, and weakly regular if any count is positive.
\begin{enumerate}
    \setlength{\itemsep}{1pt}
    \item \textit{Length scales.} Take the singular points $r_j$ as the length scales of the transformations.
    \item \textit{Parameterized transformations.} Introduce a gauge $h_z$ for each coordinate $z$ conjugate to a mode number, and a tetrad boost $\lambda$, with parameters $\alpha^{(z)}_k$ and $\kappa_k$ at the $r_k$ [\eqns{p2}{p3}].
    \item \textit{Transformed field equation.} Compute the exponents at each $r_j$ in the new gauge and tetrad, $\beta_j=C_{0j}+\sum_\nu C_{\nu j}\,\nu$ [\eqn{p4}].
    \item \textit{Asymptotic analysis.} At each boundary point, keep the exponent that the boundary condition selects.
    \item \textit{Regularization conditions.} Require $C_{\nu j}=0$ for every $\nu$ at every boundary point, and solve block by block.
    If every block is consistent, the field is geometrically regular, with as many free parameters as counted.
    \item \textit{Optional: regularizing gauge and tetrad.} Read off $h_t$, $h_\phi$ and $\lambda$.
    Check that the slices $\tilde t=$ const cross $\mathcal{H}^+$, reach the outer boundary and are spacelike, and find where they end inside the black hole.
\end{enumerate}
\smallskip
\footnotesize
The counting and Steps 1, 4 and 5 use only the radial equation, so the method runs on the exponents $\beta_j$.
Steps 2 and 3 use only that $\spin$ is the boost weight of the field and that $\omega$ and $m$ are conjugate to $t$ and $\phi$.
The spacetime geometry enters only at Step 6.
\end{algorithm}
\phantomsection\label{em:regularity}
\ipar{Regularity, and when the criterion fails}
Near a horizon $r_h$ that is a simple root of the horizon function, the two exponents of the \tk{}-type equations are $i\varpi R_h$ and $-\spin-i\varpi R_h$, with $R_h=\mathrm{Res}_{r_h}(dr_*/dr)$ and $\varpi$ the frequency in the frame co-rotating with the horizon.
Neither has a mode-independent part, so the selected exponent vanishes once the mode dependence is removed, $C_{0j}=0$.
At $r_0$, $C_{0j}$ is a mode-independent falloff, $r^{-1}$ for Kerr and the normalizable falloff at an anti-de~Sitter boundary, where the larger exponent is selected.
Since the two exponents at a horizon differ by $\spin+2i\varpi R_h$, which is not an integer for complex $\omega$, the selected Frobenius series has no logarithms, and $f$ is analytic at every regular singular boundary point.
At an irregular point, $f$ is defined by Leaver's series, convergent there only at the \qnm{} frequencies~\cite{Gajic:2019qdd,Gajic:2024xrn}.
\par A negative count in \eqn{p5} would arise if, for example, every finite singular point and $r_0$ carried a boundary condition, since the fixed residues could not then also match the power law at $r_0$.
\par The criterion does fail if one gauge must regularize \qnm{s} together with the anti-\qnm{s}, as bilinear products that pair them would require~\cite{GHSS2023,Minucci:2026dgo}.
Time reversal, $(t,\phi)\rightarrow(-t,-\phi)$, is an isometry of every spacetime of the survey and reverses the sign of the $\omega$- and $m$-dependent part of every exponent.
\qnm{s} and anti-\qnm{s} therefore require opposite residues and, for $\spin\neq0$, opposite tetrad parameters, and the combined gauge block is inconsistent unless $\omega=m=0$, even with the free residues of weakly regular fields (checked explicitly for Schwarzschild--de~Sitter).
The divergence of such products on a single foliation is therefore structural, not a defect of the coordinates~\cite{Minucci:2026dgo}.
\phantomsection\label{em:survey}
\ipar{Gauges and tetrads of the survey}
For weakly regular fields, the \textit{zero-residue choice} sets the residues at points without boundary conditions to zero, so that the height-function derivatives keep only the residues that the boundary conditions require.
The exception is where the power law at infinity needs a compensating residue, which is placed at $\rm$ (or at $r=0$ when $\rm$ is absent).
The tetrad parameters are $\kappa_k=-1$ on the black-hole factor of the horizon function and $\kappa_k=1$ elsewhere.
\ctbl{T:survey-gauge} lists the resulting gauges and tetrads.
In it, the surface gravity and angular velocity of the event horizon, and those of the cosmological horizon where there is one, are defined through the residues of $dr_*/dr$ and $d\phi_*/dr$, the radial and azimuthal functions of the principal null directions of each spacetime,
\begin{subequations}
\label{eq:kappa-Omega-gen}
\begin{align}
    \frac{1}{2\varkappa_{\rp}} &= \mathrm{Res}_{\rp}(dr_*/dr) \, , & \frac{\Omega_{\rp}}{2\varkappa_{\rp}} &= \mathrm{Res}_{\rp}(d\phi_*/dr) \, , \label{eq:kappa-Omega-gen-rp}
    \\
    \frac{1}{2\varkappa_{r_c}} &= -\mathrm{Res}_{r_c}(dr_*/dr) \, , & \frac{\Omega_{r_c}}{2\varkappa_{r_c}} &= -\mathrm{Res}_{r_c}(d\phi_*/dr) \, , \label{eq:kappa-Omega-gen-rc}
\end{align}
\end{subequations}
with one $d\phi_*/dr$, and one $\Omega^{(i)}_{\rp}$, per azimuthal angle, and $\varkappa_{r_c}>0$.
Closed forms, and the comparison with earlier gauges, are in \sec{sm:survey}.
\phantomsection\label{em:slice-ends}
\ipar{Where the slices end inside the black hole}
With $\varsigma$ as in the main text, $\tilde t\simeq t+\varsigma\,r_*$ near $\rm$, up to a finite term.
Unless $\varsigma=\pm1$, the null coordinates $t\pm r_*$ therefore diverge on every slice, and all slices end at the same corner of the region between the horizons.
This is the future timelike infinity of the other exterior (corner $L$) for $\varsigma>1$, that of our exterior for $\varsigma<-1$, and the inner bifurcation sphere for $|\varsigma|<1$, as for \BL{} slices ($\varsigma=0$).
Only for $\varsigma=\pm1$, when $\tilde t$ is an advanced or retarded time at $\rm$, do the slices cross $\mathcal{C}^+$.
Since $h_t/(dr_*/dr)\rightarrow\varsigma$ on both sides of $\rm$, the slices are spacelike just inside the region between the horizons and timelike just beyond $\mathcal{C}^+$ if $|\varsigma|>1$, and the other way round if $|\varsigma|<1$.
\phantomsection\label{em:spacelike}
\ipar{Spacelike condition for Kerr--de~Sitter slices}
In Boyer--Lindquist coordinates, the inverse Kerr--de~Sitter metric has $g^{tt}=-\Xi^2P/(\rho^2\Delta_r)$, $g^{rr}=\Delta_r/\rho^2$ and $g^{tr}=0$~\cite{Carter:1968ks}.
Here $\rho^2=r^2+a^2\cos^2\theta$, $\Delta_\theta=1+\tfrac{\Lambda}{3}a^2\cos^2\theta$, and
\begin{align}
    \label{eq:em-P}
    P \, = \, (r^2+a^2)^2-\frac{a^2\Delta_r\sin^2\theta}{\Delta_\theta} \; .
\end{align}
The normal of a slice, $d\tilde t=dt+h_t\,dr$, then has norm
\begin{align}
    \label{eq:em-norm}
    \rho^2 g^{ab}\,\partial_a\tilde t\,\partial_b\tilde t \, = \, -\frac{\Xi^2P}{\Delta_r}+h_t^2\Delta_r \, = \, \frac{\Xi^2P}{\Delta_r}\left(q_\theta^2-1\right) ,
\end{align}
with
\begin{align}
    \label{eq:em-q}
    q_\theta \, = \, \frac{h_t\,\Delta_r}{\Xi\sqrt{P}} \; .
\end{align}
A slice is therefore spacelike where $|q_\theta|<1$ if $\Delta_r>0$ (outside the horizons, where $t$ is a time coordinate), and where $|q_\theta|>1$ if $\Delta_r<0$ (between the horizons, where $r$ is the time coordinate).
On the axis, $P=(r^2+a^2)^2$ and $q_\theta=h_t/(dr_*/dr)$: the slope of the slice in the $t$--$r$ plane, $-h_t$, is compared with that of the light cone, $dr_*/dr$, the radial slope of the principal null directions.
The azimuthal function $h_\phi$ only relabels points within a slice and plays no part.
$P$ is positive for $r>0$.
Since $\sin^2\theta/\Delta_\theta$ rises from $0$ on the axis to $1$ on the equator, $|q_\theta|$ rises away from the axis where $\Delta_r>0$ and falls where $\Delta_r<0$.
Either way, the condition is hardest to meet on the equator.
At a horizon, $\Delta_r=0$ and $P=(r_h^2+a^2)^2$, so $q_\theta$ has the same limit at every angle as on the axis: $\pm1$ at $\rp$ and $r_c$, and $\varsigma$ at $\rm$.
Since $q_\theta$ is linear in $h_t$, and hence in $(\alpha^{(t)}_-,\alpha^{(t)}_n)$, the residues allowed at each $(r,\theta)$ form a half-plane, and the allowed set is convex.
The resulting window for $\alpha^{(t)}_n$, $\varsigma_{\max}$, and the checks over the $(a,\Lambda)$ plane are in \sec{sm:kds}.

\clearpage
\setcounter{equation}{0}
\setcounter{table}{0}
\setcounter{figure}{0}
\setcounter{section}{0}
\setcounter{secnumdepth}{1}
\renewcommand{\theequation}{SM\arabic{equation}}
\renewcommand{\thetable}{SM\Roman{table}}
\renewcommand{\thefigure}{SM\arabic{figure}}
\renewcommand{\thesection}{SM\arabic{section}}
\renewcommand{\theHequation}{SM\arabic{equation}}
\renewcommand{\theHtable}{SM\arabic{table}}
\renewcommand{\theHfigure}{SM\arabic{figure}}
\renewcommand{\theHsection}{SM\arabic{section}}
\def\ceqn#1{Eq.~(\ref{#1})}
\onecolumngrid
\begin{center}
\textbf{\large Supplemental Material for ``Regularizing black hole quasinormal modes from their boundary conditions''}
\end{center}
\vspace{0.5em}
\twocolumngrid

\par This Supplemental Material is organized as follows.
\Sec{sm:counting} gives the counting criterion for geometric regularity, and \sec{sm:assumptions} the assumptions of the method.
\Sec{sm:kerr} gives the regularization conditions for Kerr.
\Sec{sm:survey} gives the singular structure, counting and closed-form height-function derivatives of the survey, with the basis for the novelty statements of \ctbl{tab:summary} of the Letter.
\Sec{sm:flow} shows the steps of the method as a flow chart.
\Sec{sm:interior} describes where the slices end inside the black hole.
\Sec{sm:kds} gives the derivation and checks of the Kerr--de~Sitter corner-$L$ gauge, with a note on the ring gauge; the spacelike condition it uses is derived in the End Matter of the Letter.
Full derivations, including the relation between gauge, tetrad and similarity transformations, the comparison with the hyperboloidal tetrad, and the dagger transformation, are given in the companion paper~\cite{London:2026bpv}.
Equation, table, figure and section numbers with an SM prefix refer to this Supplemental Material.
All others refer to the Letter.

\section{Counting criterion for geometric regularity}
\label{sm:counting}
\par Let the radial equation, \eqn{p1} of the Letter, have singular points $r_0=\infty$ and $r_1,\dots,r_{N-1}$, all finite ones regular.
We write $n_r^{(F)}=N-1$ for the number of finite regular singular points, and $n_i^{(\infty)}\in\{0,1\}$ for whether $r_0$ is irregular.
Let $n_\gamma$ be the number of symmetry-adapted coordinates $z$ transformed by the gauge of \eqn{p2} of the Letter.
Let $n_t$ be the number of tetrad-related mode numbers: $n_t=1$ for \tk{}-type fields, whose spin weight is $\spin$, and $n_t=0$ for scalar fields.
The number of mode numbers is then $n_m=n_\gamma+n_t$.
Finally, let $n_b^{(F)}$ be the number of boundary conditions imposed at finite points (event and cosmological horizons), and $n_b^{(\infty)}\in\{0,1\}$ whether one is imposed at $r_0$.
\par Each exponent is affine in the mode numbers, \eqn{p4} of the Letter.
A boundary condition at a finite point $r_j$ fixes one exponent.
A boundary condition at $r_0$ fixes the net power, $\sum_{k}\beta_k$.
If $r_0$ is irregular, it also fixes the exponential rate $\beta_0$, which depends only on the $n_\gamma$ gauge mode numbers.
The number of constraints, \textit{i.e.}, of coefficients $C_{\nu j}$ that must vanish, is therefore
\begin{align}
    \label{sm:nc}
    n_c \; = \; n_m\,n_b^{(F)} \, + \, n_b^{(\infty)}\left(n_m+n_i^{(\infty)}\,n_\gamma\right) ,
\end{align}
and the number of parameters is
\begin{align}
    \label{sm:np}
    n_p \; = \; n_\gamma\left(n_r^{(F)}+n_i^{(\infty)}\right) \, + \, n_t\,n_r^{(F)} \; .
\end{align}
This counts one residue $\alpha^{(z)}_k$ per finite regular singular point and height-function derivative, together with $\alpha^{(z)}_0$ when $r_0$ is irregular, and one tetrad parameter $\kappa_k$ per finite regular singular point.
If $r_0$ is regular, a term $\alpha^{(z)}_0$ would make it irregular, so it is absent.
\par Comparing $n_c$ with $n_p$ does not decide solvability, since constraints may be redundant or inconsistent.
Instead, the system splits into $n_\gamma$ gauge blocks and one tetrad block, which are solved separately (End Matter of the Letter).
When consistent, a gauge block has $n^{(\mathrm{free})}_\gamma=n_r^{(F)}+n_i^{(\infty)}-n_b^{(F)}-n_b^{(\infty)}(1+n_i^{(\infty)})$ free parameters [\eqn{p5} of the Letter], and the tetrad block has $n^{(\mathrm{free})}_t=n_t\,(n_r^{(F)}-n_b^{(F)}-n_b^{(\infty)})$, from the tetrad conditions of \ceqn{eq:em-tetrad} of the Letter.
With $e_j$ as defined there, a single, uniform tetrad parameter would not suffice in general.
It fails for spin-weighted fields with a cosmological horizon, where $e_c=0$.
It also fails with an anti-de~Sitter boundary, where $e_0=-2$ although the horizon function has four roots.
The total number of free parameters is
\begin{align}
    \label{sm:nfree}
    n^{(\mathrm{free})} \; = \; n_\gamma\,n^{(\mathrm{free})}_\gamma \, + \, n^{(\mathrm{free})}_t \; .
\end{align}
A field is \textit{geometrically regular} if every block is consistent, \textit{strongly} so if $n^{(\mathrm{free})}=0$, and \textit{weakly} so if $n^{(\mathrm{free})}>0$.
For strongly regular fields with $n_t\,n^{(\mathrm{free})}_t=0$, the criterion reduces to
\begin{align}
    \label{sm:strong}
    n_r^{(F)}+n_i^{(\infty)} \; = \; n_b^{(F)}+n_b^{(\infty)}\left(1+n_i^{(\infty)}\right) .
\end{align}
In the weakly regular cases of the survey, the free parameters are fixed by the \textit{zero-residue choice}, defined in the End Matter of the Letter.

\section{Assumptions of the method}
\label{sm:assumptions}
\par \textit{The \pfr{} class.} \Eqns{p2}{p3} of the Letter define the transformations \pfr{} uses.
Parameters sit only at singular points of the chosen master equation.
Each height-function derivative $h_z$ has simple poles there, and a constant term only if $r_0$ is irregular.
The boost $\lambda$ is a product of powers of $(r-r_k)$.
This excludes, \textit{e.g.}, the Hawking--Hartle tetrad, whose boost contains $(r^2+a^2)^{-1}$, and the radial-fixing gauge of Kerr, whose logarithmic term sits at $r=0$.
Both regularize, but neither is in the class.
Throughout, ``unique'' means unique within the class.
The exponent $(1-\kappa_k)/2$ is chosen so that $\kappa_k=1$ is no boost and $\kappa_k=-1$ a boost by $(r-r_k)$, the two values the regularization conditions select at horizons.
\par \textit{Master equation and apparent singular points.} The singular points belong to the master equation, not to the spacetime.
The Zerilli equation for Schwarzschild has a further singular point at $r=-6M/[(\ell-1)(\ell+2)]$, whose position depends on $\ell$.
It is apparent.
Its exponents are $-1$ and $2$, independent of the mode numbers, and the Frobenius series of the smaller exponent has no logarithm.
We checked the resonance condition for several $M$, $\ell$ and complex $\omega$.
Every solution is therefore analytic there.
No parameter is attached to it, since attaching one would make the gauge $\ell$-dependent.
The \tk{}-type equations and wave equations of the survey have no apparent singular points.
\par \textit{Regularity class.} Why the selected Frobenius series has no logarithms, and the resulting regularity class, are given in the End Matter of the Letter.
\par \textit{Spin weight.} Requiring $C_{\spin j}=0$ is a convention: it asks for one tetrad for all spin weights at once. For a single field, a spin-dependent boost would serve equally well.
\par \textit{Extremal horizons.} All parameters in the survey are sub-extremal. At an extremal horizon, the double root of the horizon function makes the horizon an irregular singular point of rank one, so the radial equation has two irregular points. The counting of \sec{sm:counting} assumes at most one, at $r_0$, and its extension to two is left open.
The ways in which the criterion can fail are discussed in the End Matter of the Letter.
\section{Regularization conditions for Kerr}
\label{sm:kerr}
\par For the radial \tk{} equation in \BL{} coordinates~\cite{Teukolsky:1973ha}, we take $d\tilde t=dt+h_t\,dr$ and $d\tilde\phi=d\phi+h_\phi\,dr$, with
\begin{subequations}
    \begin{align}
        \label{ht0}
        h_t(r) \; &= \; \alpha_0+\alpha_1\frac{ \rm+\rp}{r-\rm}+\;\alpha_2\frac{ \rm+\rp}{r-\rp};
        \\
        \label{hphi0}
        h_\phi(r) \; &= \; \alpha_3 + \alpha_4 \frac{ \rm+\rp}{r-\rm}+ \alpha_5 \frac{ \rm+\rp}{r-\rp}
    \end{align}
\end{subequations}
and a boost with $\lambda=\Delta^{(1-\kappa_1)/2}$.
A single tetrad parameter suffices here, since with one per horizon the conditions give $\kappa_+=\kappa_-$.
We use the compact coordinate $\xi=(r-\rp)/(r-\rm)$.
The radial function in the new coordinates and tetrad, $P$, is written as $P=\mu(\xi)\,f(\xi)$, with $\mu(\xi)=\xi^{\mathcal{K}_0}(1-\xi)^{\mathcal{K}_1}e^{\mathcal{K}_2/(1-\xi)}$.
Here $f$ is analytic on $0\le\xi\le1$ at the \qnm{} frequencies~\cite{leaver85,Cook:2014cta,London:2023aeo}.
The exponents consistent with the \qnm{} boundary conditions are
\begin{subequations}
    \label{Ks}
    \begin{align}
        \label{Ks-0}
        \mathcal{K}_0 \; &= \;  \omega  \left(i \alpha _2 \left(\rm +\rp \right)+\frac{i \rp  \left(\rm +\rp \right)}{\rm -\rp }\right)
        \\ \nonumber 
          &\, -i m \left(\alpha_5 \left(\rm +\rp \right)+\frac{\sqrt{\rm  \rp }}{\rm -\rp }\right)
         -\frac{1}{2} \spin \left(\kappa _1+1\right)    \; 
        \\
        \label{Ks-1}
        \mathcal{K}_1 \; &= \;  1  -i \, \omega \left(\alpha _1+\alpha _2+1\right) \left(\rm+\rp\right)
        \\ \nonumber 
        & \;\;  + \spin \,\left(\kappa _1+1\right) +i m \left(\rm+\rp\right) \left(\alpha _4+\alpha_5\right)
        \\
        \label{Ks-2}
        \mathcal{K}_2 \; &= \; i \alpha _3 m \left(\rm-\rp\right)-i \left(\alpha _0+1\right) \left(\rm-\rp\right) \omega \; .
    \end{align}
\end{subequations}
Requiring the coefficients of $\spin$, $\omega$ and $m$ to vanish gives eight constraints on the seven unknowns $\alpha_0,\dots,\alpha_5$ and $\kappa_1$.
Their rank is seven, because the conditions from the coefficients of $\spin$ in $\mathcal{K}_0$ and $\mathcal{K}_1$ coincide.
They give $\kappa_1=-1$ and the unique solution
\begin{subequations}
    \label{reg_alphas}
    \begin{align}
        \alpha_0 \; &= \; -1\text{, }\quad\quad\quad\quad\quad\,\alpha_1 \; = \; -\frac{\rm-2 \rp}{\rm-\rp}
        \\ 
        \alpha_2 \; &= \; -\frac{\rp}{\rm-\rp} \text{, }\quad\quad \alpha_3 \; = \; 0 
        \\ 
        \alpha_4 \; &= \; \frac{\sqrt{\rm \rp}}{\rm^2-\rp^2} \text{, }\quad\quad\quad \alpha_5 \; = \; -\frac{\sqrt{\rm \rp}}{\rm^2-\rp^2} \; .
    \end{align}
\end{subequations}
for which $\mathcal{K}_0=0$, $\mathcal{K}_1=1$ and $\mathcal{K}_2=0$, so that $\mu=1-\xi\propto1/r$.
These are the height-function derivatives of \eqn{p6} of the Letter.
With $\rp+\rm=2M$ and $\rp\rm=a^2$, they take the form of \eqn{p6}, written in terms of the surface gravity and angular velocity of the event horizon,
\begin{equation}
    \label{eq:kappa-Omega}
    \varkappa_{\rp} \; = \; \frac{\rp-\rm}{2\left(\rp^2+a^2\right)} \; , \qquad \Omega_{\rp} \; = \; \frac{a}{\rp^2+a^2} \; .
\end{equation}
The quantities $1/(2\varkappa_{\rp})$ and $\Omega_{\rp}/(2\varkappa_{\rp})$ are then the residues at $\rp$ of $dr_*/dr=(r^2+a^2)/\Delta$ and $d\phi_*/dr=a/\Delta$.
These are the radial and azimuthal functions of the principal null directions.

\section{Survey}
\label{sm:survey}
\par For each spacetime, the steps of \pfr{} were carried out symbolically, with the horizon radii treated as independent parameters.
The resulting gauge and tetrad were verified on the transformed radial equation and, for the \tk{}-type cases, on the full master equation.
The spacelike character of the slices was checked separately (\ctbl{tab:summary}).
Reissner--Nordstr\"om, Kerr--Newman and Kerr--Sen are not vacuum solutions, so on them these equations describe test fields, not the coupled gravito-electromagnetic perturbations.
Kerr--Sen is taken in the Einstein frame~\cite{Sen:1992ua,Bernard:2016wqo}.
Tables~\ref{T:survey-sing} and \ref{T:survey-count} list the singular structure and the counting of \sec{sm:counting}, together with the rank of the explicit system of constraints; the regularizing gauges and tetrads are in \ctbl{T:survey-gauge} of the Letter.
The charged cases use the Dudley--Finley approximation~\cite{DudleyFinley:1979}, whose radial equation is
\begin{align}
    \label{eq:DF_radial}
    & \Delta^{-\spin}\frac{d}{dr}\!\left(\Delta^{\spin+1}\frac{dR}{dr}\right)
    + \frac{K^2-2i\spin(r-M)K}{\Delta}\,R \nonumber \\
    & \quad + \left(4i\spin\omega r - E_{\ell m}\right)R \; = \; 0 \; ,
\end{align}
with $K=(r^2+a^2)\omega-am$, $E_{\ell m}=A_{\ell m}+a^2\omega^2-2am\omega$ and $\Delta=r^2-2Mr+a^2+Q^2$.
This equation has the singular structure of Kerr.
Its regularizing height-function derivatives are
\begin{subequations}
\label{eq:H-KN}
\begin{align}
    h_t(r) \; &= \; -1 \, + \, \frac{2M(2\rp-r)-Q^2}{\Delta} \; ,
    \\
    h_\phi(r) \; &= \; \frac{a}{\Delta} \; ,
\end{align}
\end{subequations}
together with $\kappa_+=\kappa_-=-1$.
These height-function derivatives give a new slicing, not the first regularizing gauge for Kerr--Newman.
The hyperboloidal gauges used for Kerr--Newman in Refs.~\cite{Arcos:2026eis,Destounis:2026qne} are of the radial-fixing minimal type, with $h_t=(r^2+a^2)/\Delta-2-4M/r$ in the present convention.
They differ from \eqn{eq:H-KN} by $d[4M\ln(1-\rm/r)]/dr$, so that their logarithmic term lies at $r=0$ rather than at $\rm$.
For Reissner--Nordstr\"om ($a=0$),
\begin{align}
    \label{eq:H-RN}
    h_t(r) \; = \; -1 \, + \, \frac{2M(2\rp-r)-Q^2}{\Delta} \; .
\end{align}
This height-function derivative is not new: it is that of the Cauchy-horizon-fixing minimal gauge of Ref.~\cite{PanossoMacedo:2018hab}, Eq.~(139) there with $c=0$.
\begin{table*}[t]
    \centering
    \small
    \renewcommand{\arraystretch}{1.2}
    \begin{tabular}{@{}l l l l l@{}}
        \hline\hline
        Spacetime & Field & Horizon function & Finite regular singular points & $r\rightarrow\infty$ \\
        \hline
        Kerr & $\spin$ & $\Delta=r^2-2Mr+a^2$ & $\rp$ (in), $\rm$ & irregular (out) \\
        Kerr--Taub--NUT & $\spin$ & $\Delta=r^2-2Mr+a^2-n^2$ & $\rp$ (in), $\rm$ & irregular (out) \\
        Kerr--Sen & $0$ & $\Delta=r^2+2(b-M)r+a^2$ & $\rp$ (in), $\rm$ & irregular (out) \\
        Reissner--Nordstr\"om & $\spin$ & $\Delta=r^2-2Mr+Q^2$ & $\rp$ (in), $\rm$ & irregular (out) \\
        Kerr--de~Sitter & $\spin$ & $\Delta_r=(r^2+a^2)(1-\Lambda r^2/3)-2Mr$ & $\rp$ (in), $r_c$ (out), $\rm$, $r_n$ & regular \\
        Schwarzschild--de~Sitter & $\spin$ & $\Delta_r=r^2-2Mr-\Lambda r^4/3$ & $\rp$ (in), $r_c$ (out), $0$, $r_n$ & regular \\
        Reissner--Nordstr\"om--de~Sitter & $\spin$ & $\Delta_r=r^2-2Mr+Q^2-\Lambda r^4/3$ & $\rp$ (in), $r_c$ (out), $\rm$, $r_n$ & regular \\
        Kerr--anti-de~Sitter & $\spin$ & $\Delta_r=(r^2+a^2)(1+r^2/\ell^2)-2Mr$ & $\rp$ (in), $\rm$, $r_3$, $r_4$ & regular (AdS) \\
        Schwarzschild--anti-de~Sitter & $\spin$ & $\Delta_r=r^2-2Mr+r^4/\ell^2$ & $\rp$ (in), $0$, $r_3$, $r_4$ & regular (AdS) \\
        BTZ & $0$ (mass $\mu$) & $N^2=(r^2-\rp^2)(r^2-\rm^2)/(\ell^2r^2)$ & $\rp$ (in), $\rm$, $-\rp$, $-\rm$, $0$ & regular (AdS) \\
        Myers--Perry (5D) & $0$ & $\Pi-\mu r^2=(r^2-\rp^2)(r^2-\rm^2)$ & $\rp$ (in), $\rm$, $-\rp$, $-\rm$, $0$ & irregular (out) \\
        Tangherlini (5D) & $0$ & $r^2-\rp^2$ & $\rp$ (in), $-\rp$, $0$ & irregular (out) \\
        \hline\hline
    \end{tabular}
    \caption{Singular structure of the radial equations of the survey. The horizon function is the metric function whose roots are the horizon radii.
    The field is either \tk{}-type with symbolic spin weight $\spin$, or a scalar ($\spin=0$).
    Every finite singular point is a regular singular point.
    The labels ``(in)'' and ``(out)'' mark the points at which the \qnm{} boundary conditions are imposed: ingoing at the event horizon $\rp$, and outgoing at the cosmological horizon $r_c$ and at an irregular point at infinity (of rank one).
    Points without a label carry no boundary condition.
    At an anti-de~Sitter boundary, both exponents are admissible (Dirichlet or Robin conditions), and $n_b^{(\infty)}=1$.
    Here $n$ is the NUT charge, $\ell$ the anti-de~Sitter radius, $N^2$ the BTZ lapse function, $\mu$ the BTZ scalar mass, $\rm$ the inner horizon, $r_n$ the negative root of $\Delta_r$, $r_{3,4}$ the complex conjugate roots of $\Delta_r$, and $-r_\pm$ the mirror roots of the horizon function in three and five dimensions.
    For Kerr--Sen, $b$ is the dilaton charge parameter (Einstein frame).
    For Myers--Perry, $b$ is the second spin, $\mu$ the mass parameter, and $\Pi=(r^2+a^2)(r^2+b^2)$.}
    \label{T:survey-sing}
\end{table*}
\begin{table*}[t]
    \centering
    \small
    \renewcommand{\arraystretch}{1.2}
    \begin{tabular}{@{}l c c c c c c c c c l@{}}
        \hline\hline
        Spacetime & $n_\gamma$ & $n_t$ & $n_r^{(F)}$ & $n_i^{(\infty)}$ & $n_b^{(F)}$ & $n_b^{(\infty)}$ & $n_p$ & rank & $n^{(\mathrm{free})}$ & Geometric regularity \\
        \hline
        Kerr & 2 & 1 & 2 & 1 & 1 & 1 & 8 & 8 & 0 & strong \\
        Kerr--Taub--NUT & 2 & 1 & 2 & 1 & 1 & 1 & 8 & 8 & 0 & strong \\
        Kerr--Sen & 2 & 0 & 2 & 1 & 1 & 1 & 6 & 6 & 0 & strong \\
        Reissner--Nordstr\"om & 1 & 1 & 2 & 1 & 1 & 1 & 5 & 5 & 0 & strong \\
        Kerr--de~Sitter & 2 & 1 & 4 & 0 & 2 & 0 & 12 & 6 & $6=2\times2+2$ & weak \\
        Schwarzschild--de~Sitter & 1 & 1 & 4 & 0 & 2 & 0 & 8 & 4 & $4=2+2$ & weak \\
        Reissner--Nordstr\"om--de~Sitter & 1 & 1 & 4 & 0 & 2 & 0 & 8 & 4 & $4=2+2$ & weak \\
        Kerr--anti-de~Sitter & 2 & 1 & 4 & 0 & 1 & 1 & 12 & 6 & $6=2\times2+2$ & weak \\
        Schwarzschild--anti-de~Sitter & 1 & 1 & 4 & 0 & 1 & 1 & 8 & 4 & $4=2+2$ & weak \\
        BTZ & 2 & 0 & 5 & 0 & 1 & 1 & 10 & 4 & $6=2\times3$ & weak \\
        Myers--Perry (5D) & 3 & 0 & 5 & 1 & 1 & 1 & 18 & 9 & $9=3\times3$ & weak \\
        Tangherlini (5D) & 1 & 0 & 3 & 1 & 1 & 1 & 4 & 3 & $1$ & weak \\
        \hline\hline
    \end{tabular}
    \caption{Counting of \sec{sm:counting} for the survey.
    The number of parameters, $n_p$, is \eqn{sm:np}, and $n^{(\mathrm{free})}=n_\gamma n^{(\mathrm{free})}_\gamma+n^{(\mathrm{free})}_t$ is \eqn{sm:nfree}, written as the sum of its gauge and tetrad parts.
    In every case, every block is consistent, and $n_p-n^{(\mathrm{free})}$ equals the rank of the explicit system of constraints.}
    \label{T:survey-count}
\end{table*}
\subsection*{Closed-form height-function derivatives}
\par For reference, we give the height-function derivatives of the zero-residue choice of \ctbl{T:survey-gauge} of the Letter in closed form.
Here $\varkappa_{\rp}$, $\Omega_{\rp}$, $\varkappa_{r_c}$ and $\Omega_{r_c}$ are defined by the residues of \ceqn{eq:kappa-Omega-gen} of the Letter.
For Kerr, \eqn{eq:kappa-Omega-gen-rp} reduces to \eqn{eq:kappa-Omega}.
For Kerr--Taub--NUT and Kerr--Sen, as for Kerr (\eqn{p6} of the Letter) and Kerr--Newman (\eqn{eq:H-KN}),
\begin{subequations}
\label{eq:H-flat}
\begin{align}
    h_t(r) \; &= \; -1 \, + \, \frac{1}{2\varkappa_{\rp}(r-\rp)} \, - \, \frac{2M+1/(2\varkappa_{\rp})}{r-\rm} \; ,
    \\
    h_\phi(r) \; &= \; \frac{\Omega_{\rp}}{2\varkappa_{\rp}}\left(\frac{1}{r-\rp}-\frac{1}{r-\rm}\right) ,
\end{align}
\end{subequations}
where $M$ is the mass and $r_\pm$ are the roots of the respective horizon functions (\ctbl{T:survey-sing}).
For Kerr--Taub--NUT and Kerr--Sen, these height-function derivatives are new: we are not aware of a prior regularizing gauge for either spacetime.
For Kerr--, Schwarzschild-- and Reissner--Nordstr\"om--de~Sitter,
\begin{subequations}
\label{eq:H-dS}
\begin{align}
    h_t(r) \; &= \; \frac{1}{2\varkappa_{\rp}(r-\rp)} \, + \, \frac{1}{2\varkappa_{r_c}(r-r_c)} \; ,
    \\
    h_\phi(r) \; &= \; \frac{\Omega_{\rp}}{2\varkappa_{\rp}(r-\rp)} \, + \, \frac{\Omega_{r_c}}{2\varkappa_{r_c}(r-r_c)} \; ,
\end{align}
\end{subequations}
with $h_\phi$ present for Kerr--de~Sitter only.
For Kerr--de~Sitter, these height-function derivatives are the first regularizing gauge in closed form.
For Schwarzschild-- and Reissner--Nordstr\"om--de~Sitter, which already had closed-form regularizing gauges, they give new slicings.
For Kerr--de~Sitter, the prior regularizing gauges of Refs.~\cite{Dyatlov:2010hq,Vasy:2010kma,Hintz:2016gwb} follow the tortoise function near each horizon, are joined by cut-off functions in between, and do not coincide with \eqn{eq:H-dS}.
For Schwarzschild-- and Reissner--Nordstr\"om--de~Sitter, the minimal gauges of Refs.~\cite{Sarkar:2023rhp,Destounis:2023nmb} have nonzero residues at $r_n$ and, where present, at $\rm$ (and, in Ref.~\cite{Destounis:2023nmb}, at $r=0$).
The zero-residue choice sets these residues to zero.
The zero-residue gauges also differ from the minimal gauges of Ref.~\cite{Zhou:2025xta} for Schwarzschild--de~Sitter [Eq.~(21) there] and of Ref.~\cite{PanossoMacedo:2023qzp} for Reissner--Nordstr\"om--de~Sitter [Eqs.~(164) and (165) there].
Those gauges have nonzero residues at $r_n$ and $r=0$ (and at $\rm$ for Reissner--Nordstr\"om--de~Sitter), whatever the choice of compactification.
In the $\rm$-residue gauge of Kerr--de~Sitter (Ref.~\cite{London:2026bpv}), the residues at $\rm$ and $r_n$ equal those of the principal null directions instead, so that
\begin{subequations}
\label{eq:H-KdS-rm}
\begin{align}
    h_t(r) \; &= \; \frac{dr_*}{dr} \, - \, \frac{2\,\mathrm{Res}_{r_c}(dr_*/dr)}{r-r_c} \; ,
    \\
    h_\phi(r) \; &= \; \frac{d\phi_*}{dr} \, - \, \frac{2\,\mathrm{Res}_{r_c}(d\phi_*/dr)}{r-r_c} \; ,
\end{align}
\end{subequations}
with $dr_*/dr=\Xi\,(r^2+a^2)/\Delta_r$, $d\phi_*/dr=\Xi\,a/\Delta_r$ and $\Xi=1+\Lambda a^2/3$.
These height-function derivatives, like those of \eqn{eq:H-dS} and the corner-$L$ gauge, are the first regularizing gauges for Kerr--de~Sitter in closed form: they have the behavior near each horizon required in Refs.~\cite{Dyatlov:2010hq,Vasy:2010kma,Hintz:2016gwb}, without cut-off functions.
Their $a\rightarrow0$ limit, however, is not new.
It is the minimal gauge of Ref.~\cite{Sarkar:2023rhp} for Schwarzschild--de~Sitter [Eq.~(2.62) there], which likewise retains the residue of $dr_*/dr$ at $r_n$ and reverses that at $r_c$.
For Kerr--anti-de~Sitter and BTZ,
\begin{subequations}
\label{eq:H-AdS}
\begin{align}
    h_t(r) \; &= \; \frac{1}{2\varkappa_{\rp}}\left(\frac{1}{r-\rp}-\frac{1}{r-\rm}\right) ,
    \\
    h_\phi(r) \; &= \; \frac{\Omega_{\rp}}{2\varkappa_{\rp}}\left(\frac{1}{r-\rp}-\frac{1}{r-\rm}\right) .
\end{align}
\end{subequations}
\begin{figure*}[t]
    \centering
    \includegraphics[width=0.86\textwidth]{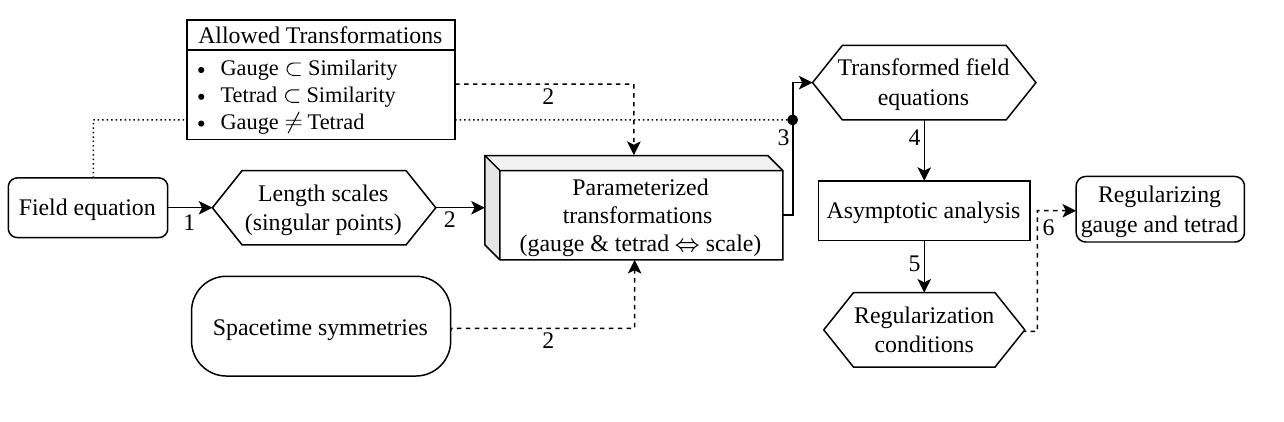}
    \caption{Parameterized field regularization.
    Numbered edges denote the order of operations.
    Dashed lines denote the (optional) steps that interpret regularization as a choice of gauge and tetrad, and dotted lines the inputs needed to evaluate a step.
    \textit{Scale} is shorthand for \textit{scaling function}.}
    \label{fig:flow}
\end{figure*}
These height-function derivatives give new slicings, with spacelike slices (\ctbl{tab:summary}).
For Kerr--anti-de~Sitter, the ingoing Eddington--Finkelstein coordinates of Ref.~\cite{Cardoso:2013pza} use the full tortoise function, which has poles at all four roots of $\Delta_r$.
The constructions of Refs.~\cite{Holzegel:2013kna,Gannot:2014boa} use cut-off functions.
For rotating BTZ, the ingoing coordinates of Ref.~\cite{Natsuume:2020snz} likewise use the full tortoise function, with poles at $\pm r_\pm$.
For $\rm=0$, \eqn{eq:H-AdS} reduces to the gauge used for non-rotating BTZ in Ref.~\cite{Carballo:2024kbk} (in its units, $\rp=\ell=1$).
For Schwarzschild--anti-de~Sitter,
\begin{align}
    \label{eq:H-SAdS}
    h_t(r) \; = \; \frac{1}{2\varkappa_{\rp}}\left(\frac{1}{r-\rp}-\frac{1}{r}\right) .
\end{align}
This height-function derivative is not new.
With $\rp=1$, as in Ref.~\cite{Boyanov:2023qqf}, it is their Eq.~(16), $h(\chi)=\ln(1-\chi)/(1+3\alpha^2)$, with $\chi=\rp/r$ and $\alpha=\rp/\ell$, since $1/(2\varkappa_{\rp})=\rp/(1+3\alpha^2)$.
The ingoing Eddington--Finkelstein coordinates of Ref.~\cite{Horowitz:1999jd} differ from it.
For the five-dimensional Myers--Perry black hole, with $\rm=ab/\rp$ and $i\in\{1,2\}$,
\begin{subequations}
\label{eq:H-MP}
\begin{align}
    h_t(r) \; &= \; -1 \, + \, \frac{1}{2\varkappa_{\rp}}\left(\frac{1}{r-\rp}-\frac{1}{r-\rm}\right) ,
    \\
    h_{\phi_i}(r) \; &= \; \frac{\Omega^{(i)}_{\rp}}{2\varkappa_{\rp}}\left(\frac{1}{r-\rp}-\frac{1}{r-\rm}\right) .
\end{align}
\end{subequations}
These height-function derivatives are the first regularizing gauge for Myers--Perry in closed form: the only prior construction, that of Ref.~\cite{Peters:2026ofa}, uses cut-off functions and is not given in closed form.
For the five-dimensional Schwarzschild--Tangherlini black hole,
\begin{align}
    \label{eq:H-Tang}
    h_t(r) \; = \; -1 \, + \, \frac{1}{2\varkappa_{\rp}}\left(\frac{1}{r-\rp}-\frac{1}{r}\right) .
\end{align}
This height-function derivative gives a new slicing.
It is the average of the in-out and out-in minimal gauges of Ref.~\cite{PanossoMacedo:2023qzp}, Eq.~(136) there.
Those gauges differ from it by $\pm \rp^2/[2r(r+\rp)]$, that is, by residues at $r=-\rp$ and $r=0$.
In each case, the residues at the remaining singular points of \ctbl{T:survey-sing} vanish.

\section{Steps of the method}
\label{sm:flow}
\par \Fig{fig:flow} summarizes the steps of \pfr{}.
The singular exponents are computed, and the boundary conditions select one at each boundary point.
Requiring the selected exponents to be independent of the mode numbers then fixes the gauge and tetrad parameters.
These parameters can be interpreted as time and azimuthal functions and a boost of the tetrad.
\par Algorithm~\ref{alg:pfr} of the End Matter of the Letter lists the same steps, with every symbol defined, and the counting that can precede them.
\section{Where the slices end inside the black hole}
\label{sm:interior}
\par The end points of the slices are classified by the ratio $\varsigma$ in the End Matter of the Letter.
\par For Kerr, the condition at $\mathscr{I}^+$ fixes the residue at $\rm$ and gives $\varsigma=2\rp/\rm-1>1$ ($1.44$ for $a/M=0.995$).
The slices therefore end at the future timelike infinity of the other exterior, are spacelike between the horizons, and are timelike beyond $\mathcal{C}^+$.
For Kerr--de~Sitter, nothing constrains the residue at $\rm$.
The zero-residue choice has $\varsigma=0$, and its slices end at the inner bifurcation sphere (\cfig{fig:kds}b of the Letter).
The $\rm$-residue and ring gauges have $\varsigma=1$ and cross $\mathcal{C}^+$.
The corner-$L$ gauge has Kerr's $\varsigma$, and its slices end at $L$, as for Kerr (\cfig{fig:kds}c).

\section{Spacelike slices in Kerr--de~Sitter: the corner-$L$ gauge}
\label{sm:kds}
\par \textit{Causal criterion.}
The criterion is derived in the End Matter of the Letter.
With $P$ of \ceqn{eq:em-P} and $q_\theta=h_t\Delta_r/(\Xi\sqrt{P})$ of \ceqn{eq:em-q}, a slice is spacelike where $|q_\theta|<1$ if $\Delta_r>0$, and where $|q_\theta|>1$ if $\Delta_r<0$.
The criterion is hardest to meet on the equator, and at a horizon $q_\theta$ tends to $\pm1$ at $\rp$ and $r_c$, and to $\varsigma$ at $\rm$, at every angle.
\par
\begin{figure}[t]
    \centering
    \includegraphics[width=\columnwidth]{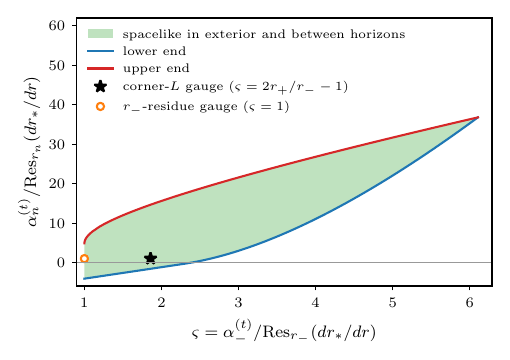}
    \caption{Allowed residues of the Kerr--de~Sitter \pfr{} family ($a/M=0.995$, $\Lambda M^2=0.03$, with $\alpha^{(t)}_-=\varsigma R_-$). Inside the green region the slices end at corner $L$ and are spacelike in the exterior and between the horizons, at every polar angle. Blue: lower end of the window [\eqn{eq:sm-cnrc} for $\varsigma<2.19$]. Red: upper end. Star: the corner-$L$ gauge, \eqn{p9} of the Letter. Open circle: the $\rm$-residue gauge, where the region meets $\varsigma=1$. The region is convex and closes at $\varsigma_{\max}=6.10$.}
    \label{fig:sm-window}
\end{figure}

 \textit{The allowed residues.}
Write $R_k=\mathrm{Res}_{r_k}(dr_*/dr)$, so that $dr_*/dr=\sum_kR_k/(r-r_k)$, $R_-=-1/(2\varkappa_{\rm})$ and $R_c=-1/(2\varkappa_{r_c})$.
In \eqn{p7} of the Letter, write also $\alpha^{(t)}_-=\varsigma R_-$.
Then
\begin{align}
    \label{eq:sm-family-rs}
    h_t \, = \, \frac{dr_*}{dr} \, - \, \frac{2R_c}{r-r_c} \, + \, \frac{(\varsigma-1)R_-}{r-\rm} \, + \, \frac{\alpha^{(t)}_n-R_n}{r-r_n} \; ,
\end{align}
and the $\rm$-residue gauge of \eqn{eq:H-KdS-rm} is $\varsigma=1$, $\alpha^{(t)}_n=R_n$.
The slices end at corner $L$ if and only if $\varsigma>1$ (\sec{sm:interior}).
Between the horizons $q_\theta$ is continuous, tends to $1$ at $\rp$ and to $\varsigma>1$ at $\rm$, and must satisfy $|q_\theta|>1$, so $q_\theta>1$ throughout.
In the exterior, $|q_\theta|<1$.
With $B=\Xi\sqrt{P}/\Delta_r$, these read $h_t<B$ between the horizons and $-B<h_t<B$ in the exterior.
At each $(r,\theta)$, both are linear in $(\varsigma,\alpha^{(t)}_n)$, so the allowed set is an intersection of half-planes, and hence convex.
The allowed $\varsigma$ form one interval, $1<\varsigma<\varsigma_{\max}$, and for each $\varsigma$ the allowed $\alpha^{(t)}_n$ form one window.
The ends of the window are the extrema over $(r,\theta)$ of $(r-r_n)(\mp B-h_b)$, with $h_b$ the right-hand side of \eqn{eq:sm-family-rs} without its last term.
At the cosmological horizon the next-order condition on the equator gives the lower end in closed form for moderate $\varsigma$ ($1<\varsigma<2.19$ for $a/M=0.995$, $\Lambda M^2=0.03$),
\begin{align}
    \label{eq:sm-cnrc}
    \alpha^{(t)}_n \, > \, & (r_c-r_n)\left[\frac{\Xi a^2}{2(r_c^2+a^2)}-\frac{2R_+}{r_c-\rp}-\frac{(\varsigma+1)R_-}{r_c-\rm}\right]
    \nonumber \\
    & -\,R_n \; .
\end{align}
The upper end is set on the equator in the middle of the exterior, except just above $\varsigma=1$, where it is set between the horizons (\fig{fig:sm-window}).
For $a/M=0.995$, $\Lambda M^2=0.03$, the window closes at $\varsigma_{\max}=6.10$.
As $\varsigma\rightarrow1^+$, it tends to $-4.08<\alpha^{(t)}_n/R_n<4.86$, which contains the $\rm$-residue gauge.
The corner-$L$ gauges therefore join continuously onto it.
\par \textit{Closed form.}
The corner-$L$ gauge of \eqn{p9} of the Letter is \eqn{eq:sm-family-rs} with $\alpha^{(t)}_n=R_n$ and Kerr's $\varsigma=2\rp/\rm-1$, which is greater than one at every spin.
Then $(\varsigma-1)R_-=-(\rp-\rm)/(\varkappa_{\rm}\rm)$.
As $\Lambda\rightarrow0$, its residue at $\rm$ tends to that of the Kerr gauge, $-(2M+1/(2\varkappa_{\rp}))$.
For $a/M=0.995$, $\Lambda M^2=0.03$: $\varsigma=1.858$, $\alpha^{(t)}_-=-9.442M$, and $\alpha^{(t)}_n=R_n=4.316M$ lies in the window $-1.58<\alpha^{(t)}_n/R_n<14.66$.
Its azimuthal function can be taken as in \eqn{eq:H-KdS-rm}.
\par
\begin{figure}[h!]
    \centering
    \includegraphics[width=0.95\textwidth]{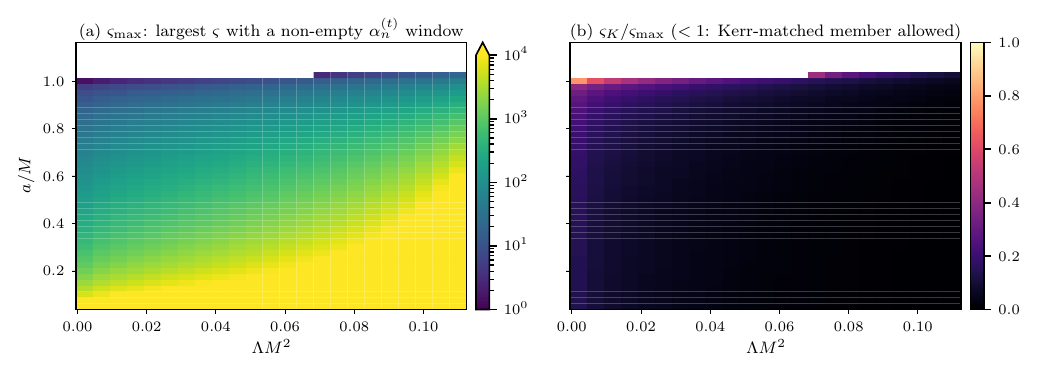}
    \caption{Corner-$L$ gauges over the $(a,\Lambda)$ plane. (a) $\varsigma_{\max}$, the largest $\varsigma$ for which some $\alpha^{(t)}_n$ gives slices that end at corner $L$ and are spacelike in the exterior and between the horizons (log scale, with colours saturating at $10^4$ and the search stopping at $10^7$). (b) $\varsigma/\varsigma_{\max}$ for Kerr's $\varsigma=2\rp/\rm-1$. It is below $1$ everywhere. White: no sub-extremal Kerr--de~Sitter black hole.}
    \label{fig:sm-scan}
\end{figure}

 \textit{Checks.}
On a grid of $45$ spins ($0.05\le a/M\le1.15$) and $23$ values of $\Lambda$ ($0.002\le\Lambda M^2\le0.11$), $906$ points have four real roots $r_n<0<\rm<\rp<r_c$.
At each point, $\varsigma_{\max}$ was found by bisection on the width of the window.
The gauge of \eqn{p9} was checked on $2\times10^4$ radii per region at $25$ angles in $[0,\pi/2]$, together with the next-order conditions at $\rp$ and $r_c$.
A corner-$L$ gauge exists at every point.
Everywhere, $\varsigma_{\max}\ge1.48$ (smallest at the extremal edge with small $\Lambda$), and Kerr's $\varsigma$ lies below $\varsigma_{\max}$ (\fig{fig:sm-scan}).
The closed form of \eqn{p9} is spacelike in the exterior and between the horizons, at every angle, at all $906$ points.
Beyond $\mathcal{C}^+$, $q_\theta\rightarrow\varsigma>1$, so, as for Kerr, the time function is timelike there.
The slices from the exterior never reach that region.
\par \textit{Slices spacelike down to the ring.}
Requiring spacelike slices also beyond $\mathcal{C}^+$, down to the ring singularity, fixes both free residues.
Spacelike slices on both sides of $\mathcal{C}^+$ need $\varsigma=1$.
In addition, $q_\theta(0)=h_t(0)/[\Xi(1-\sin^2\theta/\Delta_\theta)^{1/2}]$ diverges on the equator unless $h_t(0)=0$, so the slices next to the ring are spacelike only if $h_t(0)=0$.
Using $\sum_kR_k/r_k=-\Xi$, these give the \textit{ring gauge},
\begin{align}
    \label{eq:H-KdS-ring}
    h_t(r) \, = \, \frac{dr_*}{dr} \, + \, \frac{1}{\varkappa_{r_c}(r-r_c)} \, + \, \frac{r_n\bigl(\Xi-1/(\varkappa_{r_c}r_c)\bigr)}{r-r_n} \; .
\end{align}
The ring gauge is spacelike in all three regions, at all angles, on a grid of $5537$ sub-extremal points with $0.02\le a/M\le1.15$ and $0.002\le\Lambda M^2\le0.11$.
Thirteen points on the extremal edge were confirmed with $40$-digit arithmetic.
Its slices cross $\mathcal{C}^+$ rather than end at a corner.
The condition is, however, imposed where data in the exterior no longer determine the solution~\cite{Dafermos:2017dbw,Cardoso:2017soq}.
It also lapses as $a\rightarrow0$, so the ring gauge, unlike the $\rm$-residue gauge, does not reduce to the Schwarzschild--de~Sitter gauge of Ref.~\cite{Sarkar:2023rhp}.
\onecolumngrid
\vspace*{\fill}

\end{document}